\documentclass[twocolumn,amsmath]{aastex702}
\hypersetup{hypertexnames=false}
\usepackage{longtable}
\usepackage{url}
\DeclareUnicodeCharacter{2212}{\ensuremath{-}}
\DeclareUnicodeCharacter{2009}{\,}
\DeclareUnicodeCharacter{202F}{\,}
\DeclareUnicodeCharacter{00A0}{~}

\providecommand{\apjl}{Astrophys. J. Lett.}
\providecommand{\apjs}{Astrophys. J. Suppl. Ser.}
\providecommand{\aap}{Astron. Astrophys.}

\shorttitle{Millisecond-scale structures in stellar winds}
\shortauthors{Lan et al.}

\begin{document}

\title{Millisecond-scale structures in stellar winds of massive stars probed by fast radio bursts}

\author{H. T. Lan}
\affiliation{School of Astronomy and Space Science, Nanjing University, Nanjing 210093, China.}
\email{} 

\correspondingauthor{F. Y. Wang}
\author{F. Y. Wang}
\affiliation{School of Astronomy and Space Science, Nanjing University, Nanjing 210093, China.}
\email[show]{fayinwang@nju.edu.cn}

\author{Y. Ni}
\affiliation{Chen-Ning Yang Institute for Advanced Study, Tsinghua University, Beijing 100084, China.}
\affiliation{Wizard Intelligence Learning Lab, Shanghai 200127, China.}
\email{} 

\author{Z. Y. Zhao}
\affiliation{School of Astronomy and Space Science, Nanjing University, Nanjing 210093, China.}
\email{} 

\author{G. Gr{\"a}fener}
\affiliation{Argelander-Institut f{\"u}r Astronomie der Universit{\"a}t Bonn, Auf dem H{\"u}gel 71, 53121 Bonn, Germany.}
\email{} 

\author{H. Xu}
\affiliation{National Astronomical Observatories, Chinese Academy of Sciences, Beijing 100101, China.}
\email{} 

\author{Q. Wu}
\affiliation{International Centre for Radio Astronomy Research, Curtin University, Bentley, WA, Australia}
\email{} 

\author{Z. G. Dai}
\affiliation{Department of Astronomy, University of Science and Technology of China, Hefei 230026, China.}
\email{} 
\begin{abstract}
Mass loss through powerful stellar winds is a key process regulating the structure and evolution of massive stars and their interaction with the ambient environment. Diagnostics of stellar mass-loss rates are strongly affected by wind clumping. Previous spectroscopic and X-ray observations have constrained the characteristic crossing timescales of stellar-wind clumps to the 10–10$^3$ s range. However, whether clumps exist on even shorter timescales remains unknown. Recent observations support that some repeating fast radio bursts (FRBs) reside in massive binary systems. Here, we
report millisecond-timescale clumps revealed through rotation measures (RMs)
of repeating FRBs. This finding extends the scale of clumps by five orders of magnitude. Hydrodynamic line-deshadowing instability simulations successfully reproduce the stochastic RM fluctuations of FRBs observed over hourly to daily timescales, but fail to generate structures small enough to account for the fastest variations. These findings motivate a more comprehensive physical model for wind clumping, with implications for estimation of stellar mass-loss rates and, consequently, the evolution of massive stars.
\end{abstract}

\section{Introduction}\label{sec:intro}

Massive stars lose a significant fraction of their mass through powerful stellar winds, which regulate their evolution, shape the interaction with binary companions, and inject energy and momentum into the surrounding interstellar medium~\citep{Puls2008,Vink2022}. Stellar winds play a central role in many astrophysical processes, including the evolution of massive binaries, the formation of compact objects, and the chemical and dynamical feedback of galaxies~\citep{Smith2014,Langer2012,Hopkins2011}. Despite their importance, the physical structure of massive-star winds on small spatial scales remains poorly understood. In particular, observations and simulations have demonstrated that these winds are highly inhomogeneous, consisting of dense clumps, rarefied regions, and shocks rather than smooth outflows~\citep{Lepine2008,Martinez-Nunez2014,Martinez-Nunez2017,Sundqvist2018,Brands2025,Perry2026}. However, direct observational constraints on the spatial scales and magnetic structures of these inhomogeneities remain limited~\citep{Eversberg1998,Lepine2008,Martinez-Nunez2014,Hawcroft2021,Lai2022}.

The theoretical understanding of massive-star winds has evolved from the classical smooth-wind description to a picture dominated by intrinsic small-scale structure~\citep{Puls2008}. The Castor–Abbott–Klein (CAK) theory successfully explained the acceleration of radiatively driven winds and provided the foundation for estimating the mass-loss rates of hot massive stars~\citep{Castor1975}. However, the assumption of a stationary and homogeneous wind was later challenged by the discovery of the line-deshadowing instability (LDI), which arises from the strong sensitivity of the radiative line force to velocity perturbations~\citep{Owocki1984,Owocki1988}. Nonlinear development of the LDI naturally produces dense clumps, rarefied regions, and shocks, fundamentally changing our understanding of stellar-wind structure and the interpretation of mass-loss measurements~\citep{Driessen2022}. Observational studies using spectroscopy and X-ray diagnostics have subsequently provided strong evidence for wind clumping and established the importance of inhomogeneous winds in massive-star astrophysics~\citep{Eversberg1998,Lepine2008,Martinez-Nunez2014,Lai2022}. Spectral analyses of massive stars and their winds provide evidence for wind clumping, using the so-called micro-clumping approach to reproduce clumping-sensitive spectral features \citep{Hamann1998}. Nevertheless, direct observational diagnostics primarily probe density-dependent quantities and typically access wind variability on timescales of \(\sim10\)--\(10^{3}\) s, leaving both smaller-scale structures and their magnetic properties poorly constrained. Thus, despite decades of theoretical and observational progress, the magnetized structure of massive-star winds on sub-second timescales remains largely unexplored.

Fast radio bursts (FRBs) are millisecond-duration radio transients of extragalactic origin with extremely high brightness temperatures, providing sensitive probes of the plasma along their propagation paths~\citep{Lorimer2007,Bailes2022,Zhang2023}. Their dispersion measure (DM) traces the integrated electron column density, ${\rm DM}=\int n_e dl$, with the free electron density $n_e$, while the rotation measure (RM) probes the magnetized plasma through ${\rm RM}=0.812\int n_e B_{\parallel}dl$, where $B_{\parallel}$ is the magnetic-field component along the line of sight. In particular, repeating FRBs enable time-resolved measurements of RM variations over timescales from seconds to years~\citep{Hilmarsson2021,Xu2022,Mckinven2023,Feng2025}.

Observations demonstrate that some repeating FRBs show diverse RM variations, including quasi-periodic variations~\citep{Xu2025,Liang2025}, sign reversals~\citep{Wang2022,Anna-Thomas2023,Kumar2023}, RM flares~\citep{Li2026} and constant phase~\citep{Xu2022,Dial2026}. These characteristics can be naturally explained in the physical scenarios in which the FRB source resides in a binary system with a massive stellar companion~\citep{Wang2022,Rajwade2023,Xu2025,Li2026,Dial2026}.
Other models, such as supernova remnants and magnetar outflows, cannot readily explain the observed RM variations (see \textbf{Section~\ref{sec:alt}}). Analogous systems have been found in the
Milky Way, such as PSR B1259-63 with a massive star~\citep{Johnston1996}. If such environments are prevalent among at least a subset of repeating FRBs, the rapidly varying polarimetry of these sources offers a unique means to probe magnetized density structures within massive-star winds~\citep{Zhao2023}. Compared with traditional stellar-wind diagnostics, which mainly constrain density inhomogeneities, high-cadence RM measurements are directly sensitive to both density and magnetic-field fluctuations, opening a new window on small-scale clumps and turbulence in circumstellar plasma.

In Section~\ref{sec:obs}, we present the RM variability of three repeating FRBs on timescales ranging from milliseconds to days.
Section~\ref{sec:models} describes our simulations of line-driven stellar winds and the calculation of synthetic RMs.
In Section~\ref{sec:results}, we compare the simulated and observed RM variations and estimate the spatial scales probed by the bursts.
We discuss possible origins of the rapid RM variations and their implications for wind clumping in Section~\ref{sec:discussion} and summarize our conclusions in Section~\ref{sec:conclusions}.

\section{Observations and RM Variability of Repeating FRBs}\label{sec:obs}

\subsection{FAST Observations and Polarization Data}\label{sec:fast}

The initial search for rapid RM variability was performed using calibrated FAST L-band (1.0--1.5 GHz) polarization observations of three active repeating sources: FRB 20201124A, FRB 20220529, and FRB 20240114A. FRB 20201124A was monitored between April and June 2021, yielding 1,863 detected bursts, of which 1,103 bright bursts have reliable RM measurements \citep{Xu2022}. FRB 20220529 was monitored from June 2022 to September 2024, with 1,156 detected bursts and 591 valid RM measurements available in our dataset \citep{Li2026}. FRB 20240114A was observed between January 2024 and May 2025, during which 17,356 bursts were detected and 6,131 bright bursts were included in the published polarization catalog, with 6,124 valid RM measurements retained in our analysis~\citep{ZhangJS2025,Wang2026}. These extensive observations provide densely sampled RM time series spanning timescales from milliseconds to years. Bursts with missing or nonphysical RM uncertainties were excluded. Adjacent burst pairs separated by less than $1~{\rm s}$ were identified, and candidates showing RM differences significantly larger than their combined measurement uncertainties were selected for further analysis. 

As an additional test of RM ordering, we select adjacent bursts with $0<\Delta t<1~{\rm s}$ and $|\Delta{\rm RM}|>3\sigma_\Delta$, where $\sigma_\Delta=(\sigma_1^2+\sigma_2^2)^{1/2}$ and each $\sigma_i$ is the larger of the reported lower and upper $1\sigma$ errors. 

\begin{figure*}[!tp]
    \centering
\includegraphics[width=\textwidth,height=0.71\textheight,keepaspectratio]{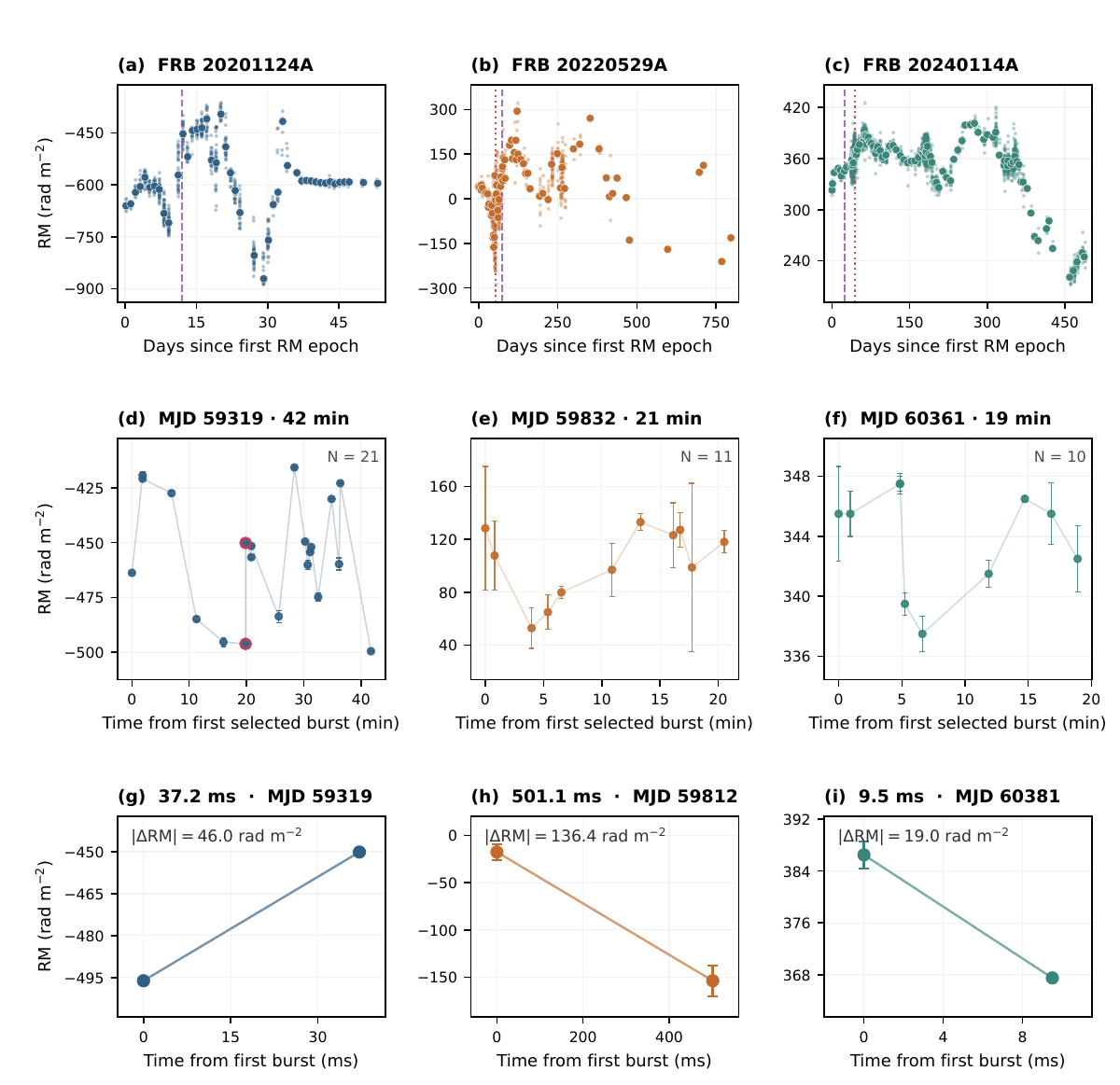}
    \caption{
    \textbf{Rotation measure variability from daily to millisecond timescales for three active repeating fast radio bursts.}
    \textbf{a--c}, Long-term RM evolution of three active FRBs. Faint points show individual burst measurements, and larger filled circles show daily median RMs.
    Purple dashed lines mark the epochs selected for the intra-session examples, and pink dotted lines mark the rapid-pair epochs.
    \textbf{d--f}, Representative intra-session RM variations on MJD 59319, 59832 and 60361, respectively. Error bars indicate the reported $1\sigma$ uncertainties. Open circles in \textbf{d} identify the pair shown in \textbf{g}.
    \textbf{g--i}, Adjacent-burst examples with time separations of $37.2$, $501.1$ and $9.5~{\rm ms}$ and corresponding $|\Delta{\rm RM}|$ values of $46.0$, $136.4$ and $19.0~{\rm rad\,m^{-2}}$.
    }
    \label{fig:rm_multiscale}
\end{figure*}

\subsection{RM Variability from Days to Milliseconds}\label{sec:variability}

The exceptionally high burst rates and long-term monitoring of active repeating FRBs by the Five-hundred-meter Aperture Spherical radio Telescope (FAST) allow their magneto-ionic environments to be sampled over a wide range of timescales, as illustrated in Figure~\ref{fig:rm_multiscale}. In addition to the RM variations observed on day- and hour-long timescales, we identify significant millisecond-scale RM variations in FRB 20201124A, FRB 20220529A, and FRB 20240114A. These rapid changes extend the observed RM variability to a previously unexplored temporal regime. In the analysis, burst pairs separated by less than one {\rm second} were selected, with the additional requirement that the RM difference exceed five times the combined measurement uncertainty.
As shown in Table~\ref{tab:rm_timescale_counts}, this conservative criterion identifies 28, 1, and 122 sub-second RM-variation events in FRB 20201124A~\citep{Xu2022}, FRB 20220529~\citep{Li2026}, and FRB 20240114A~\citep{Wang2026}, respectively. Table~\ref{tab:rm_subsecond_pairs} lists the pairs above $3\sigma$. The smaller number of detected events in FRB 20220529 may partly reflect the limited number of reliable RM measurements and their relatively large uncertainties, which reduce the sensitivity to significant short-timescale variations~\citep{Li2026}. Remarkably, the RM variation extends well into the millisecond regime. In FRB 20240114A, \textbf{81} of the 122 events occur within $0.1\,{\rm s}$, including five pairs separated by less than $10\,{\rm ms}$. FRB 20201124A similarly shows 20 significant events within $0.1\,{\rm s}$.

One of the most striking cases was discovered from FRB 20201124A observed on 15 April 2021 (other examples shown in \textbf{Appendix~\ref{app:cross}}). As shown in Figure~\ref{fig2}, two adjacent bursts separated by $37.2 $ ${\rm ms}$ have RM of $-496.16\,{\rm rad\,m^{-2}}$ and $-450.11\,{\rm rad\,m^{-2}}$, respectively, corresponding to a RM change of $\simeq46.0\,{\rm rad\,m^{-2}}$. With a propagated RM uncertainty of $0.20\,{\rm rad\,m^{-2}}$, the difference has a formal significance of $228\sigma$. Further verification of the polarization spectra confirms that the two bursts have different RMs (see \textbf{Section~\ref{sec:verify}}). Together with the large population of independently identified sub-second events, these measurements demonstrate that substantial RM variations can occur on timescales down to milliseconds to tens of milliseconds. Such rapid RM variability reveals structure in the magneto-ionic environment on temporal scales far below those previously accessible with spectroscopic or X-ray diagnostics of massive-star winds~\citep{Oskinova2006,Lepine2008}.

\begin{table*}[!tp]
  \centering\small
  \caption{\textbf{Significant RM differences between adjacent bursts across logarithmic timescale intervals.}
  Counts are reported separately for significance thresholds of $3\sigma$ and $5\sigma$.}
  \label{tab:rm_timescale_counts}
  \setlength{\tabcolsep}{3pt}
  \renewcommand{\arraystretch}{1.0}
  \begin{tabular}{@{}p{0.24\textwidth}p{0.10\textwidth}p{0.16\textwidth}p{0.16\textwidth}p{0.16\textwidth}p{0.10\textwidth}@{}}
    \hline
    FRB source & Threshold & $10^0$--$10^1$ ms & $10^1$--$10^2$ ms & $10^2$--$10^3$ ms & Total \\
    \hline
    FRB 20201124A & $>3\sigma$ & 0 & 30 & 9 & 39 \\
                  & $>5\sigma$ & 0 & 20 & 8 & 28 \\
    \hline
    FRB 20220529A & $>3\sigma$ & 0 & 0 & 3 & 3 \\
                  & $>5\sigma$ & 0 & 0 & 1 & 1 \\
    \hline
    FRB 20240114A & $>3\sigma$ & 8 & 150 & 88 & 246 \\
                  & $>5\sigma$ & 5 & 76 & 41 & 122 \\
    \hline
    Total         & $>3\sigma$ & 8 & 180 & 100 & 288 \\
                  & $>5\sigma$ & 5 & 96 & 50 & 151 \\
    \hline
  \end{tabular}
\end{table*}

\subsection{Verification of Millisecond RM Variations}\label{sec:verify}

\begin{figure*}[!tp]
    \centering
    \includegraphics[width=\textwidth,height=0.71\textheight,keepaspectratio]{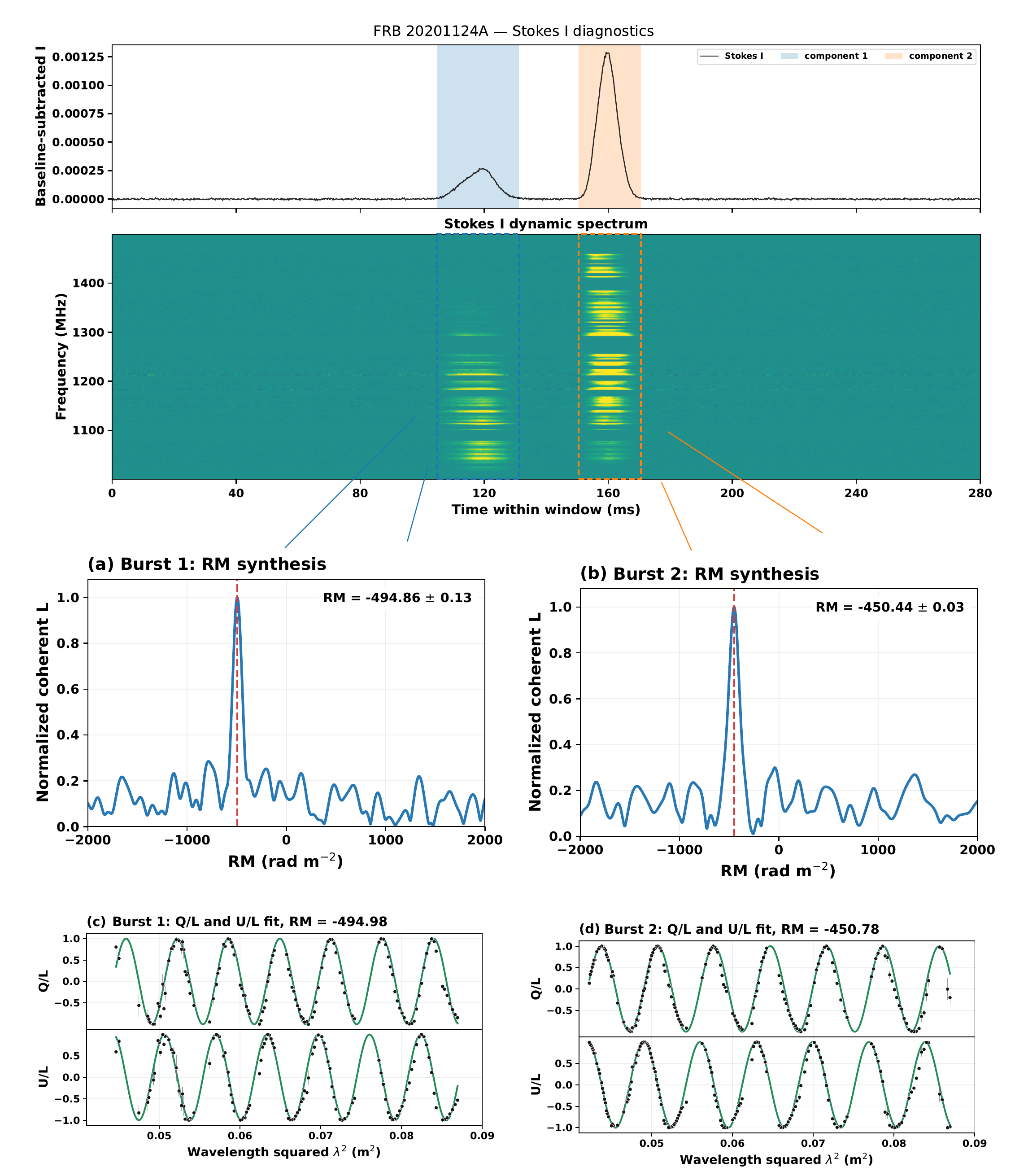}
    \caption{
    \textbf{Rotation measures of the two closely separated bursts of FRB 20201124A as shown in Figure~\ref{fig:rm_multiscale}.}
    The top panels show the baseline-subtracted Stokes $I$ time profile and the corresponding dynamic spectrum, with the two burst components highlighted by shaded regions in the profile.
    \textbf{a-b}, RM-synthesis spectra for Burst 1 and Burst 2, yielding ${\rm RM}_1=-494.86\pm0.13~{\rm rad\,m^{-2}}$ and ${\rm RM}_2=-450.44\pm0.03~{\rm rad\,m^{-2}}$, respectively.
    \textbf{c-d}, Direct $Q$--$U$ fits to the normalized Stokes parameters $Q/L$ and $U/L$ as functions of $\lambda^2$ for Burst 1 and Burst 2, giving ${\rm RM}_1=-494.98~{\rm rad\,m^{-2}}$ and ${\rm RM}_2=-450.78~{\rm rad\,m^{-2}}$, respectively. Black points show the measurements with propagated $1\sigma$ uncertainties, and green curves show the fitted models.
    Both methods demonstrate the RM difference of about $44~{\rm rad\,m^{-2}}$ between the two bursts.
    }
    \label{fig2}
\end{figure*}

To verify that the large RM differences were not introduced by the catalog level analysis, a subset of the most significant burst pairs was independently reprocessed from the polarization data. The calibration procedure followed that adopted in the original FAST analyses \citep{Jiang2020,Xu2022,Li2026,Wang2026}. Polarization calibration was carried out with \textsc{PSRCHIVE}, using the injected noise-diode signal to determine the relative gain and phase offsets between the two polarization channels under a single-axis receiver model \citep{Hotan2004}. The resulting corrections were applied to the full-Stokes data before the RM measurements were repeated. This calibration approach has been extensively tested in previous FAST polarization studies and provides the basis for the independent verification performed here \citep{Jiang2020,Xu2022,Li2026,Wang2026}.

Following the polarization calibration, the RM of each selected burst was independently determined using two complementary methods: RM synthesis and direct $Q$--$U$ fitting \citep{Burn1966,Brentjens2005,Sun2015,Mckinven2021}. RM synthesis was first used to search over a broad RM range and identify the global maximum in coherent linear polarization, providing an initial estimate of the RM. The complex linear polarization is defined as
\begin{equation}
P(\lambda^2)=Q(\lambda^2)+iU(\lambda^2).
\end{equation}
For each trial RM, the polarization vector was coherently de-rotated according to
\begin{equation}
P_{\rm derot}(\lambda_k^2)=P(\lambda_k^2)\exp\left[-2i\,{\rm RM}(\lambda_k^2-\lambda_0^2)\right],
\end{equation}
where $\lambda_0$ is the reference wavelength. The corresponding coherent linear-polarization amplitude was calculated as
\begin{equation}
L({\rm RM})=\left|\sum_k w_kP(\lambda_k^2)\exp\left[-2i\,{\rm RM}(\lambda_k^2-\lambda_0^2)\right]\right|,
\end{equation}
where $w_k$ denotes the weight of the $k$th frequency sub-band. The trial RM that maximizes $L({\rm RM})$ was adopted as the RM-synthesis estimate.

A more precise RM measurement was subsequently obtained through direct fitting of the frequency-dependent normalized Stokes parameters $Q/L$ and $U/L$. For a Faraday-rotated linearly polarized signal, the polarization position angle evolves as
\begin{equation}
{\rm PA}(\lambda^2)={\rm PA}_0+{\rm RM}(\lambda^2-\lambda_0^2),
\end{equation}
and the corresponding normalized Stokes parameters are
\begin{equation}
\frac{Q}{L}=\cos\left[2\left({\rm PA}_0+{\rm RM}(\lambda^2-\lambda_0^2)\right)\right],
\end{equation}
and
\begin{equation}
\frac{U}{L}=\sin\left[2\left({\rm PA}_0+{\rm RM}(\lambda^2-\lambda_0^2)\right)\right].
\end{equation}
The RM and ${\rm PA}_0$ were determined by minimizing the joint $\chi^2$ of the $Q/L$ and $U/L$ spectra, with the propagated uncertainties of the normalized Stokes parameters included in the fit. The RM obtained from the RM-synthesis peak was used as the initial value for the $Q$--$U$ fitting, thereby reducing the possibility of convergence to a local minimum.

The two approaches give mutually consistent RM measurements while independently confirming the large RM difference between the two closely separated bursts from FRB 20201124A on 15 April 2021. RM synthesis gives ${\rm RM}_1=-494.86\pm0.13~{\rm rad\,m^{-2}}$ and ${\rm RM}_2=-450.44\pm0.03~{\rm rad\,m^{-2}}$, while the corresponding $Q$--$U$ fits yield ${\rm RM}_1=-494.98~{\rm rad\,m^{-2}}$ and ${\rm RM}_2=-450.78~{\rm rad\,m^{-2}}$. The agreement between the two methods shows that the large RM difference is robust against the choice of RM-measurement technique.

\section{Numerical Simulations of Line-driven Stellar Winds}\label{sec:models}

The observed RM variability provides a direct opportunity to test whether the magnetized structures predicted in line-driven stellar winds can account for the temporal behavior seen in active repeating FRBs. To investigate in detail whether clumps generated by the LDI can account for the observed RM variability, hydrodynamic simulations of line-driven stellar winds were performed using three distinct approaches.

\subsection{Physical Model and Line-deshadowing Instability}\label{sec:ldi}

We performed two-dimensional hydrodynamic (HD) simulations with MPI-AMRVAC~\citep{Keppens2023} to investigate how the line-deshadowing instability (LDI) generates wind structure. The mass and momentum equations for the global wind models are
\begin{equation}
\frac{\partial\rho}{\partial t}+\nabla\cdot(\rho\mathbf v)=0,
\label{eq:ldi_continuity}
\end{equation}
\begin{equation}
\frac{\partial(\rho\mathbf v)}{\partial t}
+\nabla\cdot\left(\rho\mathbf v\mathbf v+p\mathbf I\right)
=\rho\left(\mathbf g_{\rm eff}+\mathbf g_{\rm line}\right),
\label{eq:ldi_momentum}
\end{equation}
where $\rho$, $\mathbf v$ and $p$ denote the mass density, velocity and gas pressure, and $\mathbf I$ is the identity tensor. We assume that shock heating is removed by rapid cooling and adopt an isothermal closure,
\begin{equation}
p=a^2\rho,\qquad a^2=\frac{k_{\rm B}T}{\mu_{\rm mol}m_p},
\label{eq:ldi_isothermal}
\end{equation}
rather than evolving an energy equation \citep{Driessen2021,Driessen2022}. Here $a$ is the isothermal sound speed and $\mu_{\rm mol}$ is the mean molecular weight. Gravity and electron-scattering acceleration are combined as
\begin{equation}
\mathbf g_{\rm eff}=-\frac{GM_*(1-\Gamma_e)}{r^2}\hat{\mathbf r},
\qquad \Gamma_e=\frac{\kappa_eL_*}{4\pi cGM_*},
\label{eq:ldi_gravity}
\end{equation}
with $\kappa_e$ the electron-scattering opacity. Physical parameters and numerical settings are summarized in Table~\ref{tab:ldi_setups}. For the adopted stellar and wind parameters, the weak surface field of $5~{\rm G}$ is expected to have little influence on the development of the LDI, so we use HD simulations to obtain the wind density structure. This approximation is supported by the similar clump morphologies found in weakly magnetically confined and non-magnetic winds~\citep{Driessen2021}. Magnetic fields are introduced in the RM postprocessing of these HD models.

The LDI arises when a velocity perturbation Doppler-shifts absorbing material out of the shadow of upstream gas, increasing the line acceleration and amplifying the perturbation. All three HD models use the same non-Sobolev smooth-source-function (SSF) framework, in which the line force depends on non-local density and velocity and includes both direct stellar radiation and diffuse scattered radiation~\citep{Driessen2021,Sundqvist2018}. The global and local implementations share this physical description of Doppler de-shadowing and diffuse line drag; their angular quadratures and spatial geometries differ \textbf{(Appendix~\ref{app:ssf})}.

\begin{table*}[!tp]
  \centering\small
  \caption{\textbf{Physical parameters and numerical settings of the three wind models.}}
  \label{tab:ldi_setups}
  \setlength{\tabcolsep}{3pt}
  \renewcommand{\arraystretch}{1.0}
  \begin{tabular}{@{}p{0.28\textwidth}p{0.22\textwidth}p{0.22\textwidth}p{0.22\textwidth}@{}}
    \hline
    Parameter & Axisymmetric & Rotating equatorial & Local pseudo-planar \\
    \hline
    \multicolumn{4}{@{}p{0.94\textwidth}@{}}{Shared stellar parameters: $M_*=50M_\odot$, $R_*=20R_\odot$, $L_*=8\times10^5L_\odot$; $\rho_{\rm base}=1.2\times10^{-11}~{\rm g\,cm^{-3}}$.}\\
    \multicolumn{4}{@{}p{0.94\textwidth}@{}}{Shared line-distribution parameters: $\alpha=0.65$, $\bar Q=2000$, $Q_{\rm max}=8$, $v_{\rm th}/a=0.28$. }\\
    \multicolumn{4}{@{}p{0.94\textwidth}@{}}{All grids are uniform without AMR. Axisymmetric and Rotating equatorial model use HLL fluxes, Local pseudo-planar use HLLE fluxes, PPM reconstruction and SSPRK3 integration.}\\
    \hline
    Temperature (K) & $4.0\times10^4$ & $4.0\times10^4$ & $4.0378\times10^4$ \\
    Reference $\dot M_0$ ($M_\odot\,{\rm yr^{-1}}$) & $2\times10^{-6}$ & $2\times10^{-6}$ & $1.3\times10^{-6}$ \\
    Reference $v_{\infty,0}$ ($\mathrm{km\,s^{-1}}$) & 1880 & 1880 & 2000 \\
    Coordinates & $(r,\theta)$ & $(r,\phi)$ & $(r,y,z)$ \\
    Inner radial domain & $1$--$6R_*$ & $1$--$6R_*$ & $1$--$2R_*$ \\
    Transverse domain & $0\leq\theta\leq\pi$ & $0\leq\phi<2\pi$ & $0\leq y,z\leq0.1R_*$ \\
    Transverse boundary & Polar parity & Periodic & Periodic \\
    Velocity-seed amplitude & $10^{-5}$ & $10^{-4}$ & Inherited restart state \\
    Line acceleration & Radial & Radial & Radial and lateral \\
    Representative $y_{\rm ray}$ & 0.5 & 0.5 & --- \\
    Frequency quadrature & Simpson & Simpson & Uniform, weight $\Delta x$ \\
    \hline
  \end{tabular}
\end{table*}

\subsection{Global Wind Simulations}\label{sec:global}

We use three complementary geometries to distinguish orbital sampling, intrinsic wind evolution and transverse structure. The axisymmetric model follows the wind in a meridional $(r,\theta)$ plane. Its relaxed one-dimensional CAK initial state is weakly perturbed to break angular symmetry. A fixed base density, extrapolated subsonic radial velocity and polar parity conditions allow the wind structure to develop dynamically. Revolving a selected density snapshot about the symmetry axis supplies the frozen three-dimensional density field used for orbital sight-line sampling. Thus, the long-term synthetic track isolates geometrical sampling of an inhomogeneous wind.

The rotating model evolves the full equatorial $(r,\phi)$ plane in the inertial frame. The stellar boundary corotates, the initial azimuthal velocity follows angular-momentum conservation, $v_\phi(r)=v_{\rm rot}R_*/r$, and a weak azimuthally varying radial-velocity seed initiates departures from symmetry. This model includes advection and interaction of structures as the wind evolves. Both global models use independent radial SSF columns: transverse velocities are evolved, but only $v_r$ enters the radiative Doppler shift, and no transverse line acceleration is applied. They therefore do not include the radiative coupling between neighboring columns.

For each global geometry, an outer HD calculation transports structures beyond the line-driven inner domain. Its inner boundary receives density and both velocity components extracted from the corresponding inner run, with interpolation in time and angle and no periodic replay. The initial outer density decreases as $r^{-2}$ and is normalized to the boundary-mean mass flux. Effective gravity, pressure and advection remain active, while $\mathbf g_{\rm line}=0$ and the optional background acceleration is disabled. The outer domain therefore follows the propagation and interaction of previously generated LDI structure, with no feedback on the inner run.

\subsection{Local Three-dimensional HD and MHD Simulations}\label{sec:local}

To investigate clump fragmentation and transverse scales in greater detail, we use the pseudo-planar approach for the local $(r,y,z)$ model with AthenaK \citep{Sundqvist2018,Stone2026AthenaK}. The underlying SSF line-force physics is the same as in the global models. Unlike the previous two-dimensional calculations, we employ a five-ray quadrature, with the four oblique characteristics treated separately to account for radiative coupling along both transverse directions. The Doppler shifts along these rays include both radial and transverse velocities \citep{Sundqvist2018}. This additional directional coupling allows us to examine how radiative interactions between neighboring columns affect the fragmentation and transverse coherence of the clumps. We perform both three-dimensional HD and MHD simulations. The gas is also assumed to be isothermal. For the MHD calculations, the governing equations are:
\begin{equation}
\frac{\partial\rho}{\partial t} +\nabla\cdot(\rho\mathbf v)=0,
\label{eq:mhd_continuity}
\end{equation}

\begin{equation}\begin{aligned}&
\frac{\partial(\rho\mathbf v)}{\partial t} +\nabla\cdot\left[\rho\mathbf v\mathbf v+\left(p+\frac{B^2}{8\pi}\right)\mathbf I-\frac{\mathbf B\mathbf B}{4\pi}\right]\\ &\qquad =\rho\left(\mathbf g_{\rm eff}+\mathbf g_{\rm line}\right),
\end{aligned}\label{eq:mhd_momentum}
\end{equation}

\begin{equation}
\frac{\partial\mathbf B}{\partial t}=\nabla\times(\mathbf v\times\mathbf B),
\label{eq:mhd_induction}
\end{equation}

\begin{equation}
\nabla\cdot\mathbf B=0,
\label{eq:mhd_divb}
\end{equation}
where $\mathbf B$ is the magnetic field. The initial magnetic field is purely radial, with $B_r=B_*(R_*/r)$ and vanishing transverse components, where $B_*=5~{\rm G}$ is the adopted surface field.

The local Cartesian mesh includes geometric source terms that retain spherical radial dilution and the geometric coupling of radial and transverse motion. Equal cell widths in all three directions, $\Delta r=\Delta y=\Delta z$, align the projected oblique characteristics with neighboring grid nodes. Periodic boundary conditions are applied in both transverse directions, allowing the rays to cross the local domain. The base density and mass-feeding velocity are fixed, with an anchored beta-law initial wind; the refined calculation is initialized from an interpolated coarse-grid snapshot and subsequently evolves on its own grid. The local line force is multiplied by the normalization factor $f_{\rm line}$ listed in Table~\ref{tab:ldi_setups}. We do not apply a near-surface enhancement of $\bar Q$ or add an exterior optical-depth tail at the local outer boundary.

The two three-dimensional MHD resolutions allow us to examine how the resolved transverse structures depend on grid spacing. Spatial resolution, internal integration step and saved-output interval are distinct quantities; a shorter output interval alone does not resolve smaller structures. We use the numerical integration and output settings in Table~\ref{tab:ldi_setups}. Magnetic amplification and field reversals are not captured by the global HD calculations, whereas their dynamical evolution is included in the local MHD simulations. The interaction with a compact-object wind is not included in either set of calculations.

\subsection{Calculation of Rotation Measures}\label{sec:rm}

For HD simulation, we calculate the RM of stellar wind by combining the HD density with a prescribed magnetic field. Motivated by the generally weak surface magnetic fields of massive stars and previous RM modeling of FRBs~\citep{Wang2022}, we adopt $B_*=5~{\rm G}$. This corresponds to a weak magnetic confinement ($\eta_*\sim2\times10^{-3}$), which is expected to have little influence on the development of the LDI and the resulting wind clumping \citep{Driessen2021}. We therefore use HD simulations to obtain the wind structure and introduce an analytic field during post-processing, rather than evolving the magnetic field with the flow. For the analytic-field calculations, we prescribe
\begin{equation}
\mathbf B(r)=B_*\left(\frac{R_*}{r}\right)^q\hat{\mathbf e}_r,
\qquad B_*=5~{\rm G},
\label{eq:rm_analytic_field}
\end{equation}
where $\hat{\mathbf e}_r$ is the radial unit vector. We use $q=2$ for orbital sampling of the axisymmetric wind snapshot and $q=1$ for the equatorial maps and time series, matching the respective post-processing prescriptions. The latter is a phenomenological radial weighting rather than a self-consistent global magnetic solution. Assuming a fully ionized wind, the electron density is $n_e=\rho/(\mu_e m_p)$, with $\mu_e=1.2$ and $m_p$ the proton mass. Along a ray from the FRB source towards the observer, we evaluate
\begin{equation}\begin{aligned}
{\rm RM}&=0.812~{\rm rad\,m^{-2}}
\\&\quad\times\int\left(\frac{n_e}{{\rm cm}^{-3}}\right)
\left(\frac{\mathbf B\cdot\hat{\mathbf n}_{\rm obs}}{\mu{\rm G}}\right)
\frac{\mathrm dl}{\rm pc},
\end{aligned}\label{eq:rm_wind_integral}
\end{equation}
where $\hat{\mathbf n}_{\rm obs}$ points towards the observer and $l$ is distance along the ray. The simulated density is interpolated onto the ray and the integral includes all wind material, rather than only cells identified as clumps \textbf{(Appendix~\ref{app:geom})}.

\section{Results}\label{sec:results}

\subsection{Characteristic Structures of LDI-generated Winds}\label{sec:structure}

\begin{figure*}[!tp]
    \centering
    \includegraphics[width=\textwidth,height=0.71\textheight,keepaspectratio]{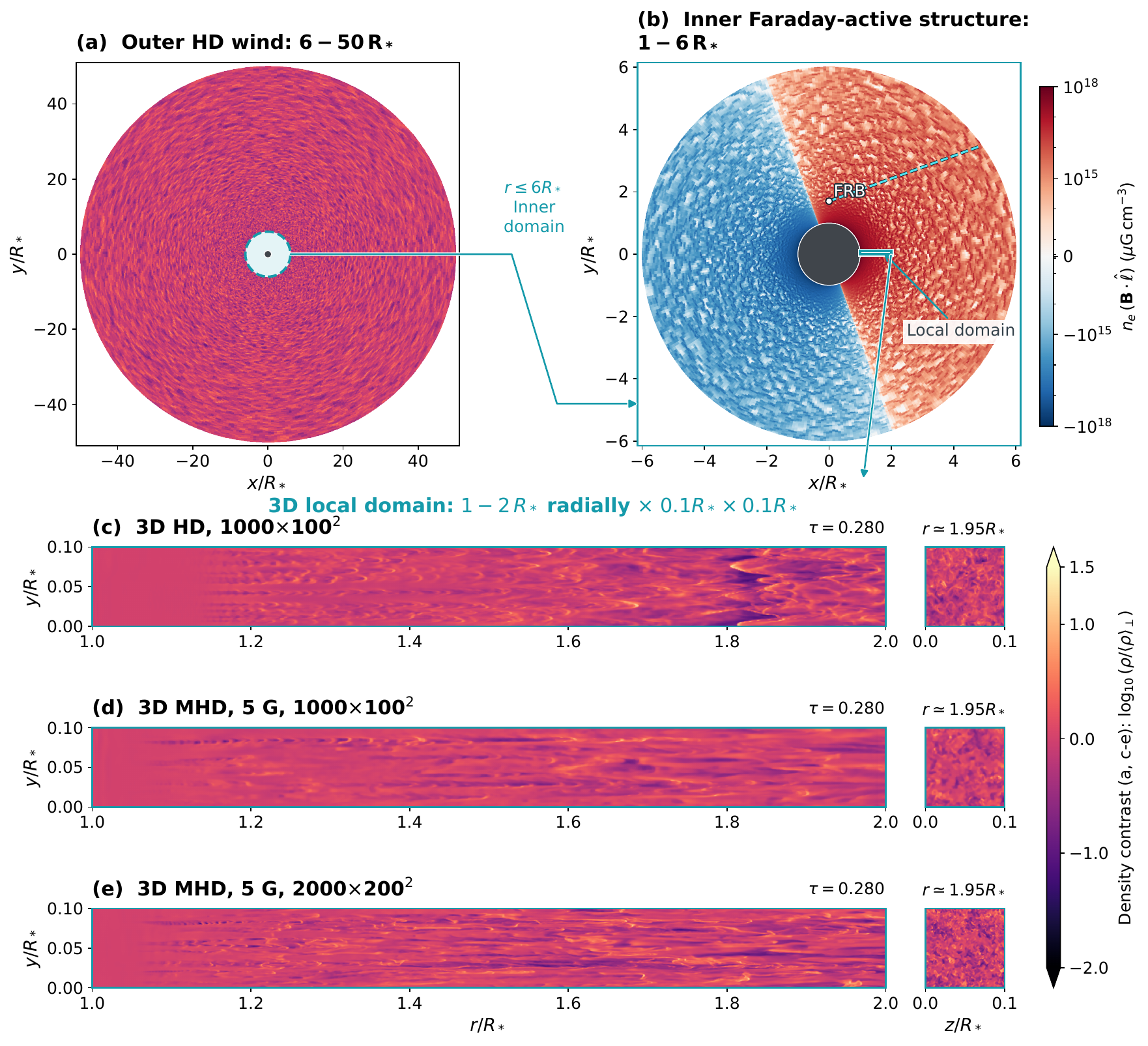}
    \caption{
    \textbf{Wind structure across corresponding outer-wind, inner-wind and local spatial domains.}
    \textbf{a}, Density contrast in the outer equatorial hydrodynamic wind over $6$--$50$ stellar radius ($R_*$), calculated without line force on a $4096\times768$ grids. The cyan circle marks the central $r\leq6R_*$ region corresponding to the inner domain in \textbf{b}.
    \textbf{b}, Signed Faraday integrand $n_eB_\parallel$ in a separate inner-wind snapshot over $1$--$6R_*$. The magnetic field is imposed analytically as $B_r=5~{\rm G}\,(R_*/r)$. The marker and dashed ray indicate the FRB source and line of sight and the panel shows that stellar winds can naturally generate the reversal of RM. A cyan rectangle illustrates a local domain spanning $1$--$2R_*$ radially and $0.1R_*$ transversely.
    \textbf{c, d, e}, Full density maps of separate pseudo-planar HD and MHD simulations on $1000\times100\times100$ and $2000\times200\times200$ grids with a local domain spanning $1$--$2R_*$ radially and $0.1R_*$ transverse. The comparison of the three panels supports that the characteristic clump size does not decrease further with increasing numerical resolution and magnetic field shows little influence on clumps.
    }
    \label{fig:wind_structure}
\end{figure*}

As shown in Figure~\ref{fig:wind_structure}, the nonlinear development of the LDI naturally produces a highly structured stellar wind consisting of dense clumps, shocks and rarefied regions. Panel (b) of Figure~\ref{fig:wind_structure} illustrates the clumpy structure formed in the inner line-driven wind, while panel (a) shows the outward propagation of these inhomogeneities into the outer wind, where the radiative line force is no longer active. The persistence of strong density contrasts in the outer region demonstrates that LDI-generated clumps can survive and be advected to large distances from the central star. In panel (b), an analytic magnetic field is further introduced to visualize the signed Faraday integrand, $n_e B_{\parallel}$, where $B_{\parallel}$ is the line-of-sight component of the magnetic field. The presence of both positive and negative contributions illustrates how changing sight-line geometries in a binary system can naturally produce RM sign reversals, while the embedded density clumps can introduce additional stochastic RM fluctuations.

To investigate the characteristic scales of these clumps and their dependence on numerical resolution, three dimension hydrodynamics (HD) simulations of LDI were also performed, as shown in panel (c) of Figure~\ref{fig:wind_structure}. Meanwhile, we also performed magnetohydrodynamics (MHD) simulations of LDI, as shown in panels (d) and (e) of Figure~\ref{fig:wind_structure}. Despite the finer structures resolved at higher resolution, the characteristic clump scales remain of order $10^{-2}$ stellar radius ($R_*$), consistent with the characteristic scales found in previous multidimensional LDI calculations~\citep{Owocki2018,Sundqvist2018}. A comparison between the $1000\times100\times100$ and $2000\times200\times200$ grids simulations reveals no apparent systematic decrease in the dominant clump scale as the grid resolution is doubled, suggesting that the characteristic structures are not determined solely by numerical resolution (see \textbf{Appendix~\ref{app:widths}}). Further comparisons between the HD and MHD simulations also indicate that the adopted weak magnetic field has only a modest influence on the overall morphology and characteristic scales of the clumps.

We compared the snapshots from each of the $1000\times100\times100$ and $2000\times200\times200$ simulations over the common dimensionless time interval. For $q=3$, the area-weighted mean extents were $0.008298R_*$ and $0.008196R_*$, respectively, corresponding to a decrease of $1.22\%$ upon grid refinement. For $q=1.5$, $2$, and $4$, the corresponding high-to-low-resolution ratios were $0.684$, $0.823$, and $0.856$. Thus, over the resolutions and time interval examined, area-dominant overdense structures retained lateral extents of order $10^{-2}R_*$, which is similar to the previous results \citep{OwockiRybicki1984,Dessart2005,Owocki2018,Sundqvist2018}.

\subsection{Comparison between Observed and Simulated RM Variations}\label{sec:compare}

\begin{figure*}[!tp]
    \centering
\includegraphics[width=\textwidth,height=0.71\textheight,keepaspectratio]{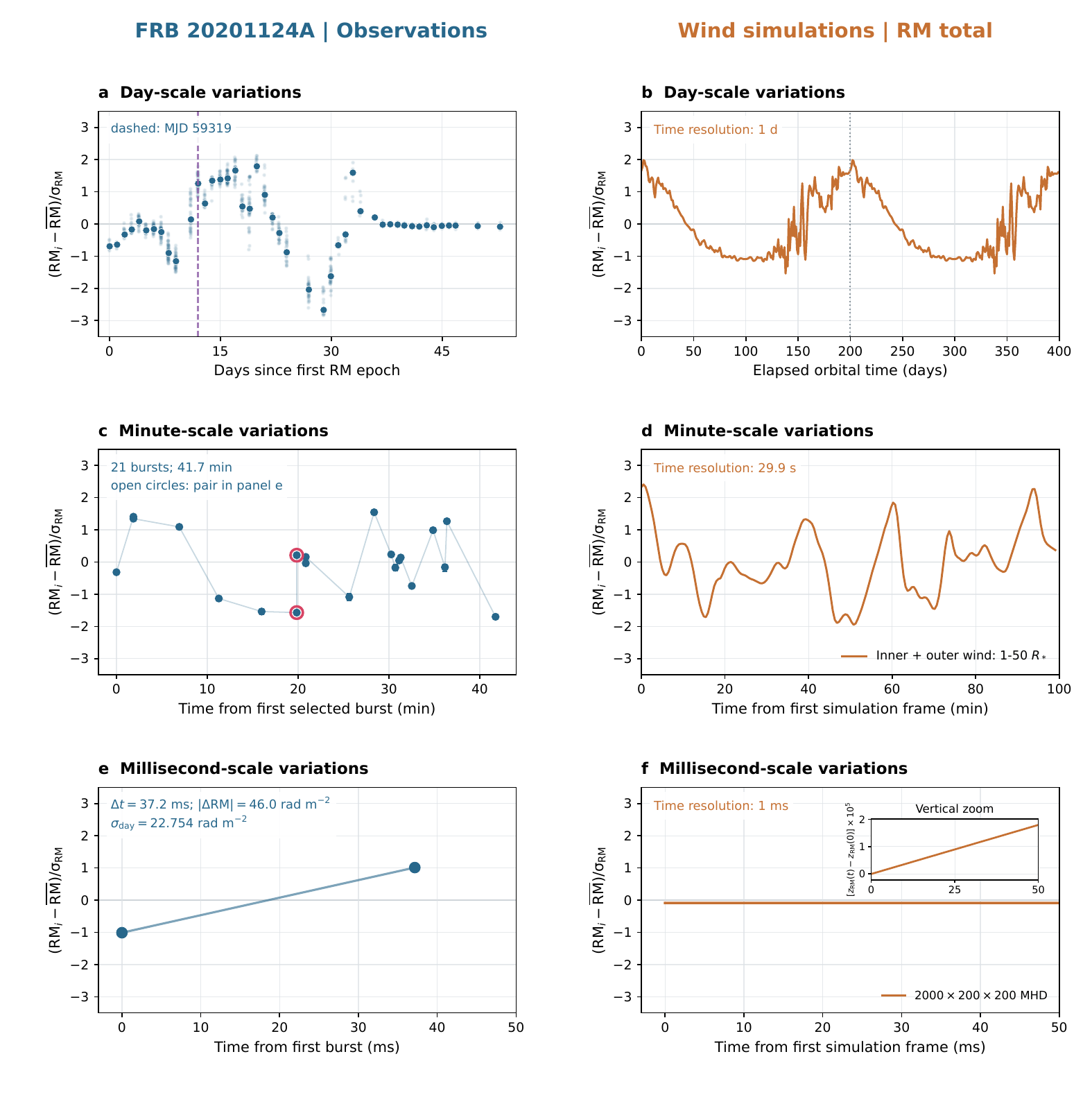}
    \caption{
    \textbf{Standardized RM variability of FRB 20201124A and illustrative wind simulation across three temporal scales.}
    \textbf{a}, Observed RM variation over days.
    \textbf{b}, Orbital sampling of a frozen wind generated by HD simulation with an imposed magnetic field.
    \textbf{c}, The $41.7$-min observation on MJD 59319, corresponding the purple line in panel \textbf{a}.
    \textbf{d}, Total RM from the evolving inner and outer HD wind simulation, with the imposed magnetic field.
    \textbf{e}, The adjacent burst pair separated by $37.2~{\rm ms}$ on MJD 59319, corresponding the red circle in \textbf{c}.
    \textbf{f}, RM evolution from the $2000\times200\times200$ local MHD simulation with approximately $1$-ms intervals, using the density and magnetic field from simulation. The timescales of the millisecond-scale variations are extremely small, with the detailed standardized RM variability illustrated in the inset. This figure shows the LDI simulations can successfully produce the RM variation qualitatively resembling the observation on minute-to-hour timescales (panels \textbf{a-d}), but fail to generate structures small enough to account for the fastest RM variations (panel \textbf{e-f}).
    }
    \label{fig:rm_timescales}
\end{figure*}

Then, the time-dependent RM along representative lines of sight through the simulated wind are calculated (see \textbf{Section~\ref{sec:rm}}).
As shown in Figure~\ref{fig:rm_timescales}, the synthetic RM variation is compared with the observations across different timescales, using FRB 20201124A as a representative example~\citep{Xu2022}.
Panels (a) and (b) show that orbital sampling of structured wind can naturally produce non-monotonic variations qualitatively resembling the observed longer-term RM evolution on timescale of several days. Panel (d) combines wind evolution and advection with a source moving on a circular orbit. The resulting irregular RM fluctuations on minute-to-hour timescales qualitatively resemble the observed intra-session variations in panel (c). The two synthetic examples illustrate different orbital configurations. FRB 20220529A and FRB 20240114A also exhibit longer-term and intra-session RM variability (Figure~\ref{fig:rm_multiscale}), for which a similar wind interpretation is plausible. This agreement links the observed longer-timescale RM fluctuations to physically generated wind inhomogeneities and supports the interpretation that time-resolved FRB polarimetry can trace clumpy structures in a massive-star wind.

However, this correspondence breaks down at the shortest observed timescales. As illustrated by the comparison in panels (e) and (f) of Figure~\ref{fig:rm_timescales}, the local MHD simulation shows a much smaller normalized millisecond RM change than observed. This comparison is illustrative because the short local sequence does not provide its own long-term RM standard deviation.

Figure~\ref{fig:rm_timescales}c contains 21 observed burst RMs from FRB 20201124A on MJD 59319, spanning $41.7~{\rm min}$; no model orbit or viewing geometry is assigned to these observations. It is important to note that the simulated RM evolution is highly sensitive to the orbital parameters and viewing geometry~\citep{Wang2022,Zhao2023}. The adopted configurations therefore represent illustrative examples rather than unique solutions for the observed systems. Consequently, Figure~\ref{fig:rm_timescales} provides a qualitative comparison between the observed and simulated RM variability, without attempting a quantitative fit to the observations.

\subsection{Spatial Scales Probed by Rapid RM Variations}\label{sec:scales}

The relevant spatial scales can be estimated as follows. In a binary system, temporal RM variations can be mapped to spatial scales through two complementary effects. First, the orbital motion of the compact object causes the line of sight to sweep transversely across different regions of the stellar wind, corresponding to a characteristic transverse scale
\begin{equation}
l_{\perp}\simeq v_{\rm orb,\perp}\Delta t .
\end{equation}
For the circular orbit used in panel (d) of Figure~\ref{fig:rm_timescales}, the characteristic orbital velocity is $v_{\rm orb}\simeq5.4\times10^{7}\,{\rm cm\,s^{-1}}$, with the projected transverse velocity depending on orbital phase and viewing angle. Second, the intrinsic advection of wind structures introduces a radial scale
\begin{equation}
l_{\parallel}\simeq v_{\rm w}\Delta t ,
\end{equation}
where a characteristic wind velocity of $v_{\rm w}\sim10^{8}\,{\rm cm\,s^{-1}}$ is adopted. These two mappings imply spatial scales of $\sim10^{9}$--$10^{10}$ cm for minute-scale variations, comparable to characteristic LDI clump scales, while hour-scale variability probes larger structures or ensembles of clumps. By contrast, second-to-millisecond RM variations correspond to only $\sim5\times10^{4}$--$5\times10^{7}$ cm from orbital sweeping and $\sim10^{5}$--$10^{8}$ cm from wind advection. Both are orders of magnitude below the characteristic density-structure scales produced in previous multidimensional LDI calculations and in our simulations. Thus, while LDI-generated wind structure can naturally account for the longer timescale RM fluctuations, the fastest observed variations require magneto-ionic structure on substantially smaller spatial scales.

\section{Discussion and Conclusion}\label{sec:discussion}

Several possible astrophysical scenarios have been proposed to explain RM variations of FRBs, including  a supernova remnant (SNR) or a pulsar wind nebula, magnetar outflows,
and orbital motion in a binary system. We will discuss them in the following subsections.

\subsection{Binary Environments of Repeating FRBs}\label{sec:binary}

Several repeating FRBs exhibit RM variations that are suggestive of a binary environment, particularly when considering the combination of long$-$term variability, possible quasi$-$periodicity, and RM sign reversals. FRB 20201124A provides one of the most compelling cases. Its RM has undergone substantial temporal variations, including pronounced changes over timescales of days, which motivated a magnetar-Be star binary interpretation involving propagation through the magnetized decretion disk of the companion. More recently, long-term FAST observations have revealed a candidate RM periodicity of approximately 26.24 days. If confirmed, this quasi-periodic behavior would provide an important clue to the presence of a periodically modulated magnetoionic environment, potentially associated with orbital motion. Another intriguing case is FRB 20220529A, for which a possible RM periodicity of approximately 200 days has been reported, although its statistical significance and physical origin remain to be established. In addition, FRB 20190520B exhibits substantial long-term RM evolution, including sign reversals, which has also been explored in the context of a magnetar$-$Be star binary model. These observations have a Galactic analogue in PSR B1259−63/LS 2883, an established pulsar--Be star binary in which pronounced RM variations and sign reversals occur as the pulsar traverses the magnetized circumstellar environment of its companion. Collectively, these systems suggest that a structured, magnetized companion environment can provide a plausible explanation for complex RM evolution in repeating FRBs. In particular, quasi-periodic RM variations, especially when accompanied by sign reversals, are potentially valuable indicators of binary-related environmental modulation.

\subsection{Alternative Origins of RM Variability}\label{sec:alt}

\subsubsection{Supernova Remnants and Pulsar Wind Nebulae}\label{sec:snr}

Although an SNR or a pulsar wind nebula can naturally produce a large and time-variable RM~\citep{Piro2018,Margalit2018}, such environments  have difficulty explaining the combination of RM sign reversals and quasi-periodic temporal evolution. In a relatively slowly evolving SNR or nebula, the dominant expectation is a secular RM decrease associated with the expansion and gradual evolution of the surrounding magnetized plasma. For an SNR expanding into a uniform interstellar medium (ISM), the asymptotic temporal evolution of the local RM is given by \citet{Piro2018}
\begin{equation}
    |\mathrm{RM}_{\rm local}| \propto
    \begin{cases}
        t^{-1/2}, & t \ll t_{\rm ST}, \\
        t^{-1/5}, & t \gg t_{\rm ST},
    \end{cases}
\end{equation}
where $t$ is the age of the SNR and $t_{\rm ST}$ is the characteristic timescale for the transition from the ejecta-dominated stage to the Sedov--Taylor stage. For an SNR expanding into a magnetized stellar wind with a density profile of $\rho_{\rm w}\propto r^{-2}$, the RM contributed by the shocked wind evolves as~\citep{Piro2018}
\begin{equation}
    |\mathrm{RM}_{\rm w}| \propto
    \begin{cases}
        t^{-2},   & t \ll t_{\rm ch}, \\
        t^{-4/3}, & t \gg t_{\rm ch},
    \end{cases}
\end{equation}
where $t_{\rm ch}$ is the characteristic timescale for the transition from the ejecta-dominated stage to the wind-dominated stage. In both environments, the expansion of the SNR leads to a secular power-law decline in the RM magnitude rather than quasi-periodic variations.

Turbulence and small-scale density or magnetic-field fluctuations may introduce stochastic RM variations, and line-of-sight magnetic-field reversals can, in principle, produce changes in the sign of the observed RM. However, these processes do not naturally generate recurrent sign change and quasi-periodic RM variation. Reproducing such behavior would require either a highly organized, periodically evolving magnetic structure or a finely balanced superposition of multiple Faraday-rotating components. Both possibilities introduce additional assumptions that are not inherent to a generic SNR or nebular environment.

Alternative Faraday screens do not naturally remove this timescale discrepancy. An expanding supernova remnant (SNR) can also provide a substantial RM and produce secular RM evolution~\citep{Piro2018,Hilmarsson2021,Zhao2021,Wang2025,Wang2026}, but its characteristic spatial and dynamical scales are about $0.1$ pc~\citep{Inoue2009,Fraschetti2010,Bandiera2019,Sano2020}, much larger than those associated with sub-second variability. In simple expanding-shell models with a slowly varying magnetic-field geometry, the SNR contribution is expected to evolve predominantly in a secular and approximately monotonic manner~\citep{Piro2018}, whereas the RM evolution observed in several active repeaters contains pronounced irregular or quasi-periodic components. In particular, FRB 20201124A exhibits strong non-monotonic RM oscillations and a RM periodicity of several tens of days~\citep{Wang2022,Xu2025}. FRB 20220529A shows evidence for a possible $\sim200$ day RM periodicity and abrupt RM increase~\citep{Liang2025,Li2026}. Such behaviors are difficult to attribute to ordinary SNR expansion and suggests that an SNR is unlikely to dominate the rapidly varying component of the RM. Although a slowly evolving SNR contribution may still be present in the total RM, it cannot naturally account for the stochastic variations extending from days down to sub-second timescales discovered here.

\subsubsection{Magnetar outflows}
As magnetars are potential central engines of FRBs, their possible contributions to the observed RM must also be considered. Unlike the ionized wind of a massive star, which can provide a dense baryonic Faraday screen, the magnetar wind is expected to be dominated by relativistic electron--positron pairs. In addition, FRBs and FRB-like radio bursts from SGR~J1935+2154 have been observed in association with X-ray bursts~\citep{CHIME/FRBCollaboration2020,Bochenek2020,Mereghetti2020,Wang2026GECAM}. The outflows associated with these X-ray bursts may also be dominated by relativistic electron--positron pairs~\citep{Ioka2020,Wada2023}. Another important type of magnetar outflow is the ejecta associated with magnetar giant flares which could eject relatively slow-moving baryonic material with $v \sim 0.1$--$0.6c$ and $M_{\rm ej} \sim 10^{25}$--$10^{26}~{\rm g}$. The best-constrained example is the 2004 giant flare of SGR~1806$-$20, for which radio imaging and the subsequent rebrightening constrained both the expansion speed and the ejecta mass~\citep{Gelfand2005,Granot2006}.

For both magnetar winds and pair-dominated outflows associated with X-ray bursts, the contributions of electrons and positrons to ordinary Faraday rotation largely cancel, and relativistic thermal motions further suppress the residual RM~\citep{Quataert2000,Yang2023RM}. Indeed, the RM of FRB~20200428D, $116\pm5.39~{\rm rad\,m^{-2}}$, agrees within uncertainties with the mean RM of later bright radio pulses, $111\pm4~{\rm rad\,m^{-2}}$~\citep{CHIME/FRBCollaboration2020,Zhu2023}. These measurements show no clear RM offset associated with the X-ray burst.

Magnetized baryonic flare ejecta have been proposed as a possible explanation for the isolated RM flare observed in FRB~20220529A~\citep{Xiao2025,Li2026}. However, the occurrence rate of giant flares is constrained to be less than approximately one event every 200 years per magnetar~\citep{Pacholski2024}, making a separate giant flare for each rapid RM change implausible. This constraint does not apply to less energetic ejections. In addition, a freely expanding or episodically ejected outflow would generally be expected to produce secular or stochastic changes in the RM, rather than recurrent, quasi-periodic evolution with sign reversals. Although magnetic-field reversals or complex outflow structures could potentially account for individual RM sign changes, reproducing the observed temporal behavior would require a coherent and periodically evolving magnetic configuration. Such a mechanism is not an inevitable consequence of magnetar outflows and would require additional physical assumptions.

Flare ejecta also face difficulties in explaining the observed millisecond RM variations owing to strong free--free absorption at early times. For typical hydrogen ejecta with masses of $10^{19}$--$10^{21}~{\rm g}$ and a maximum expansion velocity of $0.1c$, the characteristic timescale for the ejecta to become transparent to free--free absorption is a few thousand seconds, large longer than the millisecond~\citep{Xiao2025}. This makes freshly launched baryonic ejecta an unlikely explanation for the observed millisecond RM differences between adjacent bursts. Taken together, these considerations favor a structured, baryonic medium such as a massive companion's wind as the dominant Faraday screen, while allowing for a contribution from individual magnetar ejections. 

\subsubsection{Nonlinear Propagation}\label{sec:nl}

Non-linear propagation may also suppress Faraday rotation in subsequent bursts~\citep{Dial2026}. However, the nearly equal numbers of subsecond burst pairs showing increasing and decreasing $|{\rm RM}|$ (165 versus 197) suggest that this simple mechanism alone cannot generally explain the observed bidirectional RM variations.

\subsection{Limitations of DM as a Probe of Rapid Variability}\label{sec:dm}

Although the dispersion measure (DM) is physically defined as the integrated free-electron column density along the line of sight,
\begin{equation}
{\rm DM}_{\rm true}=\int n_e\,dl,
\end{equation}
the DM assigned to an individual FRB burst is not necessarily a direct measurement of this quantity. In practice, it is inferred by fitting the frequency-dependent arrival-time structure of the burst, which can be affected by intrinsic emission morphology, sub-burst drifting, and frequency-dependent propagation effects. The measured value can therefore be decomposed schematically as
\begin{equation}
{\rm DM}_{\rm model}
={\rm DM}_{\rm true}+{\rm DM}_{\rm pseudo},
\end{equation}
where ${\rm DM}_{\rm pseudo}$ represents an apparent contribution arising from chromatic time delays that are not associated with the actual electron column density.

Recent studies have highlighted the importance of these systematic effects. A systematic comparison of six DM estimation methods was performed using 2,874 bursts from FRB 20240114A observed by FAST within a single 4.4-hr session \citep{Wang2026DMmethods}. The consistency between different methods was found to depend strongly on the signal-to-noise ratio and burst morphology, with complex multi-component bursts exhibiting substantially larger discrepancies. Even after stringent selection based on inter-method consistency, the apparent DM values spanned approximately $528$--$534~{\rm pc\,cm^{-3}}$ over the observation. These variations were considered unlikely to reflect genuine changes in the line-of-sight electron column and were instead attributed primarily to intrinsic frequency-dependent emission-time structures.

Similarly, a microshot-based analysis of FRB 20220912A demonstrated that morphological contributions can produce substantial apparent DM variations in repeating FRBs \citep{Feng2026PseudoDM}. Using four microshots, a consistent reference value of ${\rm DM}_{\rm real}=219.380\pm0.004~{\rm pc\,cm^{-3}}$ was obtained, under the assumptions that the microshots have negligible intrinsic morphological delays and that the propagation DM remains stable over the sampled interval. Comparisons with the broader burst population revealed apparent DM variations of up to approximately $10~{\rm pc\,cm^{-3}}$, demonstrating that burst-to-burst variations in measured DM do not necessarily indicate changes in the surrounding plasma.

The ambiguity is particularly important for rapid variability. Across the FAST L-band observing band (1.0--1.5 GHz), an apparent DM difference of $1~{\rm pc\,cm^{-3}}$ corresponds to a differential arrival-time shift of only approximately $2.3$ ms. Such delays are comparable to the intrinsic temporal structures and frequency drifts commonly observed in FRBs, allowing relatively modest changes in burst morphology to mimic substantial DM variations. Conversely, interpreting these apparent changes as genuine variations in the electron column on short timescales would require highly compact and dense plasma structures under a simple transverse-advection scenario.

These considerations indicate that conventional burst-by-burst DM measurements are not a reliable standalone probe of the rapid magneto-ionic structures investigated here. Although carefully selected narrow bursts and microshots can provide more robust estimates of the true DM, the interpretation of apparent DM variations requires explicit consideration of intrinsic burst morphology and propagation effects. We therefore focus on RM as a complementary diagnostic that is directly sensitive to the magnetic structure of the circumstellar medium.

\subsection{Implications for Stellar-wind Microclumping}\label{sec:micro}

The discovery of such small scale structures supports the micro-clumping approach in spectroscopic modeling \citep{Hamann1998}. In this approach, it is assumed that clump sizes are small enough to allow the use of a smoothed-out opacity in the radiative transfer. This requires clump sizes significantly smaller than the Sobolev length $l_{\rm Sob}=v_{\rm th}/(\partial v/\partial r)\approx v_{\rm th} (R_\star / v_w) \approx 0.01 R_\star$ (assuming $v_{\rm th}\sim10^6{\rm cm/s}$) which is comparable to the LDI clump scales obtained for the present case.

\subsection{Possible Origins of Sub-Sobolev Structures}\label{sec:small}

The millisecond variability points to an additional hierarchy of magnetized structures below the characteristic scales captured by current LDI theory. One possibility is that the nonlinear wind contains unresolved fragmentation below the scales resolved in present radiation-hydrodynamic simulations. In hindsight, this would support the usage of the micro-clumping approach in spectroscopic wind models. Alternatively, collisions between LDI clumps and a relativistic pulsar or magnetar wind may shock, compress and fragment the stellar-wind material, generating turbulent magnetized structures on much smaller scales \citep{Bogovalov2008,Paredes-Fortuny2015}. A third possibility is that small-scale wind structure is seeded by sub-surface convection~\citep{Cantiello2009}. Iron-opacity-driven convection in massive stars can excite acoustic and gravity waves that propagate to the photosphere, producing stochastic velocity and density perturbations and potentially initiating clumping near the wind base~\citep{Cantiello2009}. In particular, this mechanism may give rise to smaller iron-rich clumps. Such perturbations may modify the onset and nonlinear development of the LDI \citep{Sundqvist2013}, potentially allowing further fragmentation into structures smaller than those resolved in our simulations. 

In conclusion, the detection of RM variability down to millisecond timescales supports that FRB polarimetry is probing a regime of stellar-wind structure not captured by current LDI calculations, motivating new clumping models of line-driven winds and their interaction with compact-object winds.

\begin{acknowledgments}

This work made use of data from the Five-hundred-meter Aperture Spherical radio Telescope (FAST), a Chinese national mega-science facility built and operated by the National Astronomical Observatories, Chinese Academy of Sciences.

This work was supported by the National Natural Science Foundation of China (grant Nos. 12625304, 12494575, 12273009 and 12393812). G.G.\ received funding by the Deutsche Forschungsgemeinschaft (DFG, German
Research Foundation) – Projekt No. 584104088.

\end{acknowledgments}




\par\noindent\emph{Competing interests:} 
There are no competing interests to declare.

\par\noindent\emph{Data, code and materials availability:} 
All the raw data is available on \url{https://fast.bao.ac.cn}. The code used in this study is available from the corresponding
author upon reasonable request.

\clearpage
\appendix

\section{Additional Verification of RM Measurements}\label{app:cross}

\begin{figure}[!htbp]
	\centering
	\includegraphics[width=\textwidth,height=0.58\textheight,keepaspectratio]{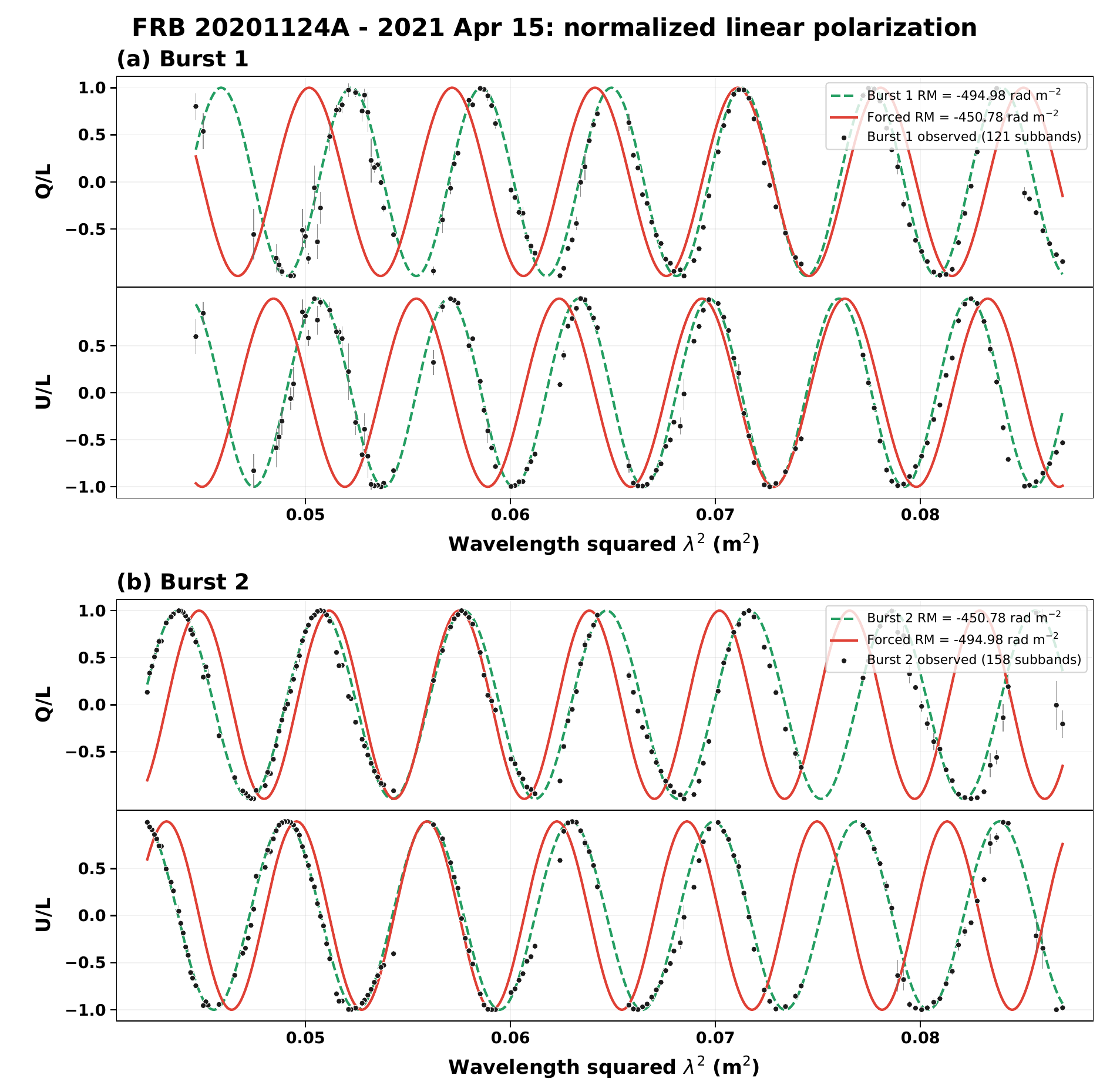}
	\caption{\textbf{Direct comparison of the rotation measures of two closely separated bursts from FRB 20201124A on 15 April 2021.} \textbf{a}, Normalized Stokes parameters $Q/L$ and $U/L$ of Burst 1 as functions of $\lambda^2$.
    Black points show the observations, the green dashed curves use the RM measured for Burst 1
    (${\rm RM}=-494.98~{\rm rad\,m^{-2}}$), and the red solid curves adopt the RM of Burst 2
    (${\rm RM}=-450.78~{\rm rad\,m^{-2}}$).
    \textbf{b}, Same as \textbf{a} for Burst 2, with the two RM values interchanged.
    In both bursts, the burst-specific RM reproduces the observed polarization evolution,
    whereas adopting the RM of the adjacent burst produces a clear phase mismatch.
    The bottom panels show the propagated $1\sigma$ uncertainties of $Q/L$ and $U/L$.}\label{fig_RM0415}
\end{figure}

To further verify that the two closely separated bursts require different RMs, a cross-fitting test was performed in which the normalized Stokes parameters $Q/L$ and $U/L$ of each burst were modeled using both its independently measured RM and the RM measured for the adjacent burst, as shown in Figure~\ref{fig_RM0415}. For both bursts, the RM measured from the burst itself accurately reproduces the observed wavelength-dependent polarization rotation, whereas adopting the RM of the neighboring burst produces a clear phase mismatch in both $Q/L$ and $U/L$. This test demonstrates that the large RM difference between the two bursts is directly encoded in their polarization spectra and cannot be explained by the formal uncertainty of the RM measurements.

\clearpage

\begin{figure}[!htbp]
    \centering
    \includegraphics[width=\textwidth,height=0.66\textheight,keepaspectratio]{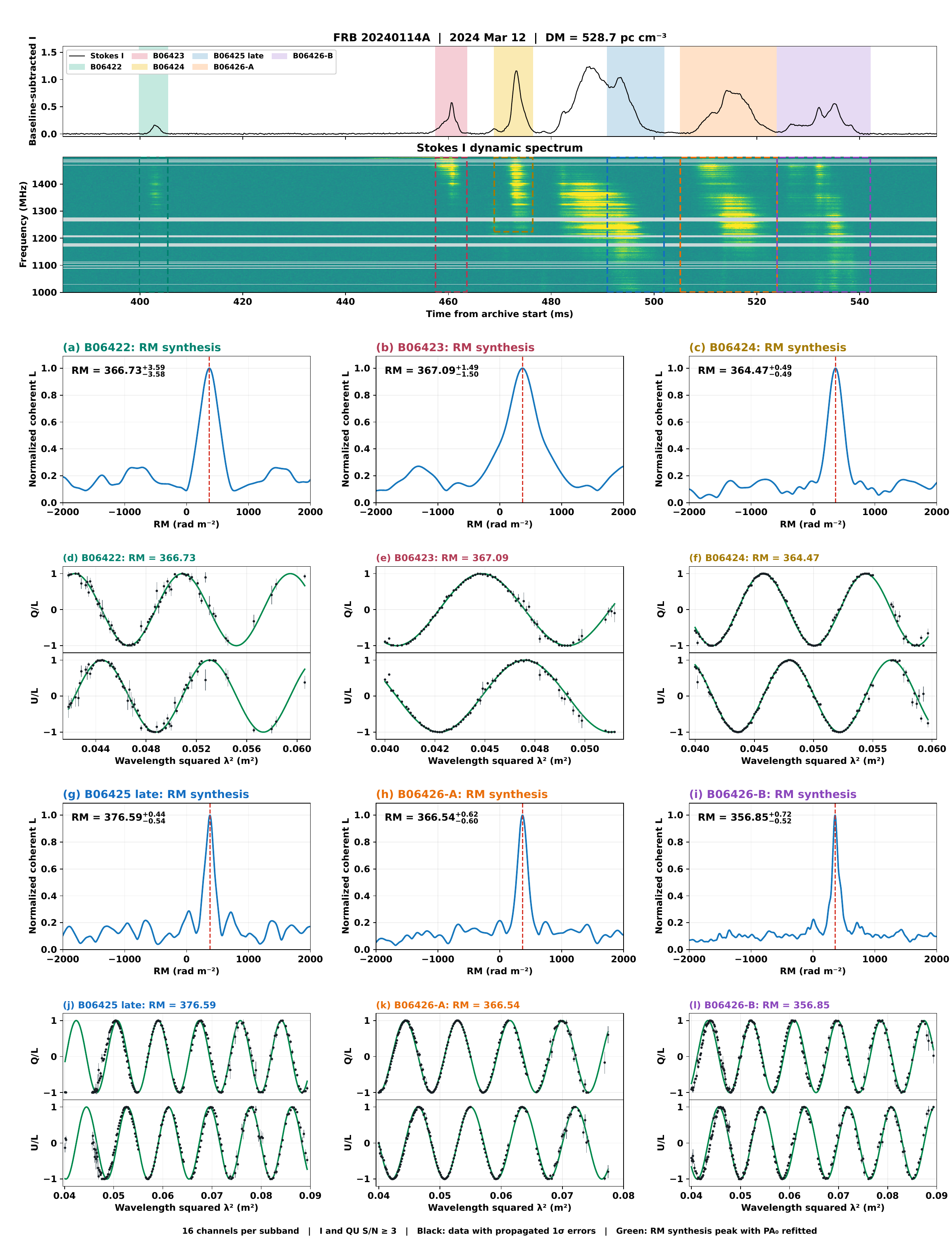}
    \caption{
    \textbf{Rotation measures of six closely separated bursts of FRB 20240114A.}
    The top panels show the baseline-subtracted Stokes $I$ time profile and the corresponding dynamic spectrum, with the six burst components highlighted by shaded regions in the profile.
    \textbf{a-c, g-i}, RM-synthesis spectra for the six bursts.
    \textbf{d-f,j-l}, The $Q$--$U$ results to the normalized Stokes parameters $Q/L$ and $U/L$ as functions of $\lambda^2$ for the six bursts. Black points show the measurements with propagated $1\sigma$ uncertainties, and green curves show the fitted models.
    The variation of the RM for the six bursts contributes a well example to study the clumps with millisecond timescales.
    }
    \label{fig_RM0312}
\end{figure}

\begin{figure}[!htbp]
	\centering
	\includegraphics[width=\textwidth,height=0.71\textheight,keepaspectratio]{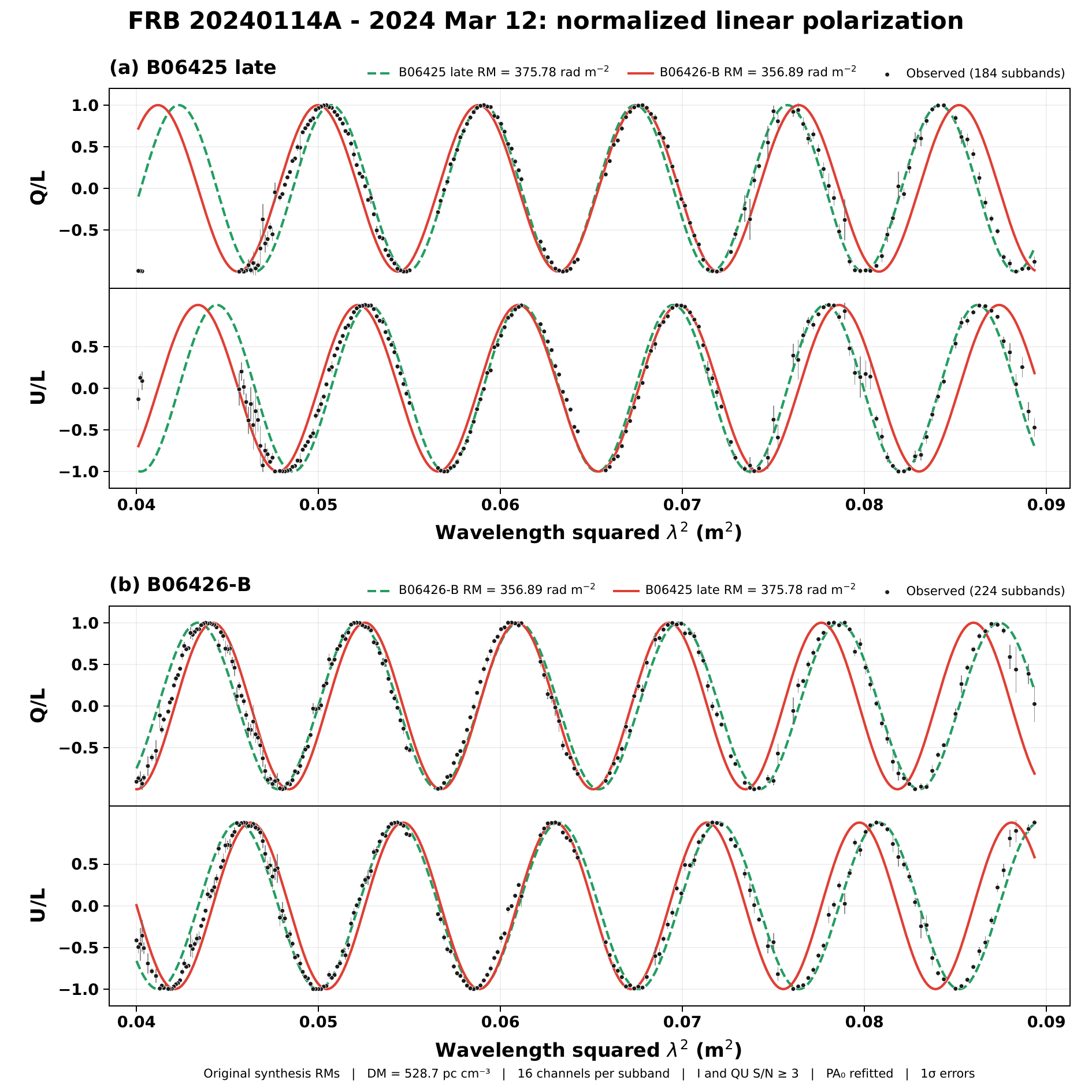}
	\caption{\textbf{Direct comparison of the rotation measures of two closely separated bursts from FRB 20240114A.}
    \textbf{a}, Normalized Stokes parameters $Q/L$ and $U/L$ of Burst 1 as functions of $\lambda^2$.
    Black points show the observations, the green dashed curves use the RM measured for Burst 1
    (${\rm RM}=$\textbf{+375.78}$~{\rm rad\,m^{-2}}$), and the red solid curves adopt the RM of Burst 2
    (${\rm RM}=$\textbf{+356.89}$~{\rm rad\,m^{-2}}$).
    \textbf{b}, Same as \textbf{a} for Burst 2, with the two RM values interchanged.
    In both bursts, the burst-specific RM reproduces the observed polarization evolution,
    whereas adopting the RM of the adjacent burst produces a clear phase mismatch.
    The bottom panels show the propagated $1\sigma$ uncertainties of $Q/L$ and $U/L$.}\label{fig_RM0312_cross}
\end{figure}

Another particularly illustrative example of rapid RM variability was observed in FRB 20240114A on 12 March 2024 (MJD 60381). As shown in Figure~\ref{fig_RM0312}, six distinct emission components were identified within a time interval of approximately $132~{\rm ms}$. The first three emission components exhibit relatively stable RM of about $366.73^{+3.59}_{-3.58}$. A markedly different behaviour is observed in the subsequent three components. The RM increases to $376.59^{+0.44}_{-0.54}~{\rm rad\,m^{-2}}$
after about 10 ms, followed by a progressive decrease to $366.54^{+0.62}_{-0.60}~{\rm rad\,m^{-2}}$ and $356.85^{+0.72}_{-0.52}~{\rm rad\,m^{-2}}$. To further examine whether the observed RM variation is directly reflected in the polarization spectra, we performed the same cross-fitting test for the B06425 and B06426-B, which exhibit the largest RM difference among the six components (Figure~\ref{fig_RM0312_cross}).

\clearpage

\begin{figure}[!htbp]
    \centering
    \includegraphics[width=\textwidth,height=0.71\textheight,keepaspectratio]{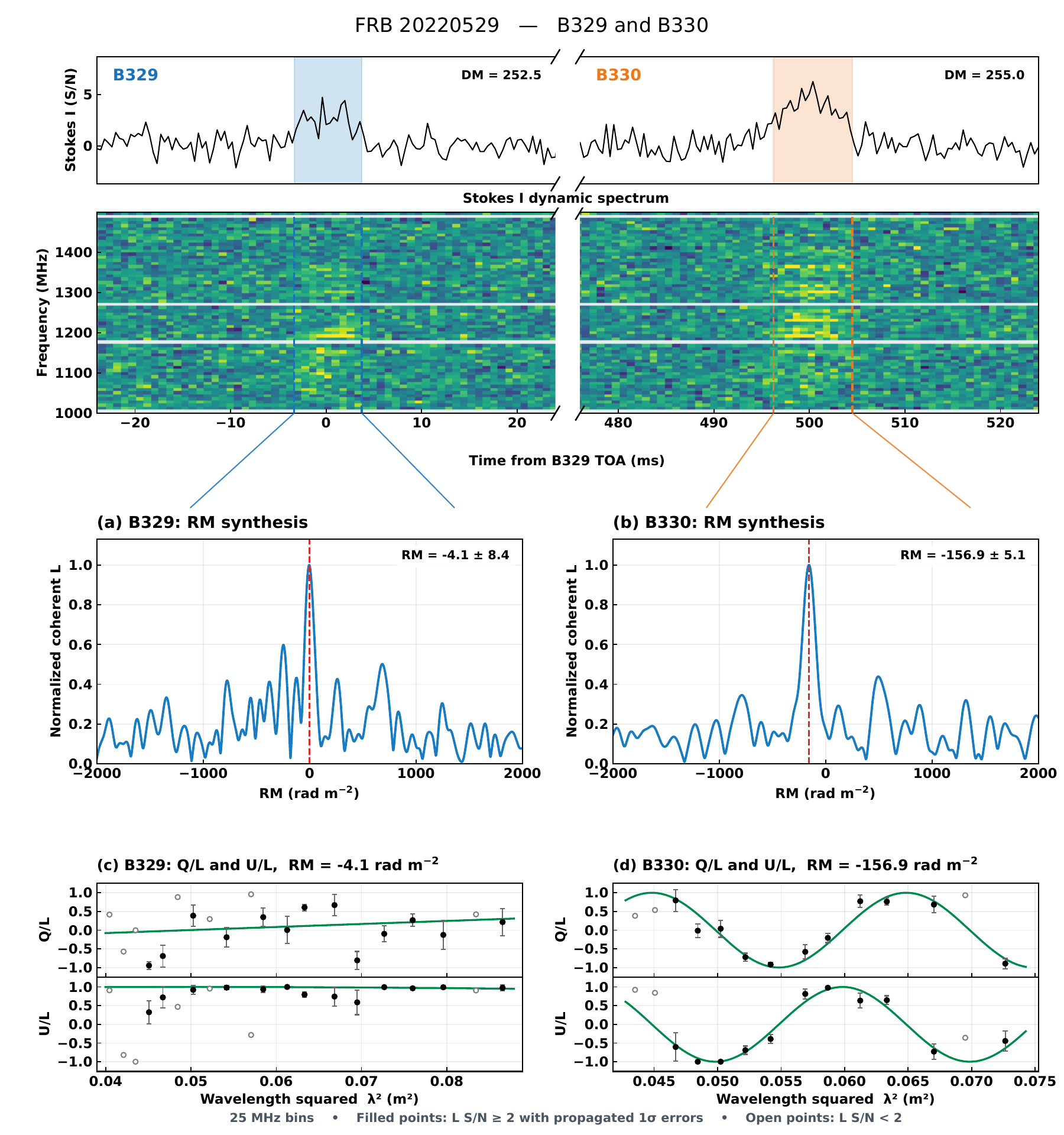}
    \caption{
    \textbf{Rotation measures of two closely separated bursts of FRB 20220529.}
    The top panels show the baseline-subtracted Stokes $I$ time profile and the corresponding dynamic spectrum.
    \textbf{a-b}, RM-synthesis spectra for the \textbf{two} bursts.
    \textbf{c-d}, The $Q$--$U$ results to the normalized Stokes parameters $Q/L$ and $U/L$ as functions of $\lambda^2$ for the \textbf{two} bursts. Black points show the measurements with propagated $1\sigma$ uncertainties, and green curves show the fitted models.
    }
    \label{fig_RM0529}
\end{figure}

A further example of rapid RM variations was observed in FRB~20220529 on MJD~59812, when two bursts (B329 and B330) separated by only $\sim 0.5$~s exhibited RMs of $-4.1 \pm 8.4$ and $-156.9 \pm 5.1~\mathrm{rad\,m^{-2}}$, respectively. Despite the relatively large measurement uncertainties arising from the low signal-to-noise ratios of the two bursts, the RM difference is clearly reflected in their polarization spectra (Figure~\ref{fig_RM0529}). While the normalized Stokes parameters $Q/L$ and $U/L$ of B329 show little systematic variation with $\lambda^2$, those of B330 exhibit pronounced sinusoidal modulations, providing direct evidence for a substantial RM difference between the two bursts.

\clearpage

\section{\textbf{Numerical Evaluation of the Line Force}}\label{app:ssf}

For the global models, we evaluate the common formalism along independent radial columns using the single-ray quadrature~\citep{Driessen2021}:
\begin{equation}
\begin{aligned}
g_{\rm line}&=g_{\rm dir}+g_{\rm diff},\\
g_{\rm dir}(r)&=g_{\rm thin}(r)b_+(r),\\
g_{\rm diff}(r)&=g_{\rm thin}(r)\frac{S(r)}{I_*}
\left(\frac{r}{R_*}\right)^2\left[b_-(r)-b_+(r)\right],
\end{aligned}
\label{eq:ldi_direct_diffuse}
\end{equation}
where $g_{\rm thin}=\bar Q\kappa_eL_*/(4\pi cr^2)$ is the optically thin ensemble line acceleration. For a uniformly bright stellar disc, the adopted source function is $S/I_*=(1-\mu_*)/2$, with $\mu_*=[1-(R_*/r)^2]^{1/2}$. The outward and inward ensemble escape probabilities are
\begin{equation}
b_\pm(r)=\Gamma(\alpha)^{1/(1-\alpha)}
\int_0^\infty
\frac{\Phi[x-u(r)]}
{\left[\bar Q t_\pm(x,r)+\bar Q/Q_{\rm max}\right]^\alpha}\,\mathrm dx,
\label{eq:ldi_escape}
\end{equation}
where $\Phi(x)=\exp(-x^2)/\sqrt\pi$, $x=(\nu/\nu_0-1)c/v_{\rm th}$, and $u(r)=\mu(r)v_r(r)/v_{\rm th}$, with $\mu(r)=[1-y_{\rm ray}(R_*/r)^2]^{1/2}$. Here $\Gamma(\alpha)$ is the Gamma function; $\alpha$, $\bar Q$ and $Q_{\rm max}$ specify the exponentially truncated power-law distribution of line strengths. The optical-depth variables are evaluated from
\begin{equation}
\begin{aligned}
t_+(x,r)&=\int_{R_*}^{r}\kappa_1\rho(r')\Phi[x-u(r')]\,\mathrm dr',\\
t_-(x,r)&=\int_r^{r_{\rm out}}\kappa_1\rho(r')\Phi[x-u(r')]\,\mathrm dr'
+t_{\rm tail}(x),
\end{aligned}
\label{eq:ldi_optical_depth}
\end{equation}
where $\kappa_1=\frac{\kappa_ec}{v_{\rm th}}$. Optical-depth increments are integrated analytically using piecewise-linear density and projected velocity, followed by numerical integration over frequency. In the global models, the finite-domain inward integral includes an approximate exterior tail with density proportional to $r^{-2}$ and constant speed. Changes in $t_+$ modify $g_{\rm dir}$ and amplify velocity perturbations, while the difference $b_--b_+$ describes the diffuse line-drag response. Their competition produces shocks, compressed structures and rarefied faster gas.

\section{Lateral Extents of Overdense Structures}\label{app:widths}

We quantified the lateral extents of overdense structures directly from the simulated density fields. At each radius $r_i$ and time $t$, we defined the density contrast as
\begin{equation}
D_{ij\ell}(t)=\frac{\rho_{ij\ell}(t)}{\bar{\rho}_i(t)},
\qquad
\bar{\rho}_i(t)=\frac{1}{N_yN_z}
\sum_{j=0}^{N_y-1}\sum_{\ell=0}^{N_z-1}
\rho_{ij\ell}(t).
\end{equation}
Cells satisfying $D_{ij\ell}>q$ were grouped into connected components using six-neighbor connectivity, including connections across both periodic transverse boundaries. We evaluated thresholds $q=1.5$, $2$, $3$, and $4$, without spatial smoothing or a shape-based selection.

For each component $k$, its lateral extent $W_{y,k}$ was defined as the shortest periodic interval containing all of its occupied lateral cells. Specifically, for sorted, distinct lateral indices
$j_1<\cdots<j_{p_k}$, with $j_{p_k+1}=j_1+N_y$,
\begin{equation}
W_{y,k}=
\left[
N_y-\max_{1\leq m\leq p_k}
(j_{m+1}-j_m)+1
\right]\Delta y,
\qquad
j_{p_k+1}=j_1+N_y.
\end{equation}
This quantity measures the full lateral span of a connected structure, rather than its curved path length or transverse thickness. Components were identified over the full computational domain before selecting those with volume-centroid radii in $1.9R_*\leq r_{c,k}<2R_*$. Components touching the outer radial boundary were excluded to avoid measuring truncated structures.

The volume-weighted mean extent was calculated separately for each snapshot and subsequently averaged with equal temporal weights:
\begin{equation}
\overline{W}_{V,y}(q,t)=
\frac{\sum_{k\in\mathcal{K}(q,t)}
V_k(t)W_{y,k}(t)}
{\sum_{k\in\mathcal{K}(q,t)}V_k(t)},
\qquad
V_k=N_k\Delta r\,\Delta y\,\Delta z.
\end{equation}
where $\mathcal{K}(q,t)$ denotes the selected components and $N_k$ is the number of cells in component $k$. Snapshots without selected components were omitted from the corresponding average.

\section{RM Calculations}\label{app:geom}

\begin{figure}[!htbp]
	\centering
	\includegraphics[width=\textwidth,height=0.71\textheight,keepaspectratio]{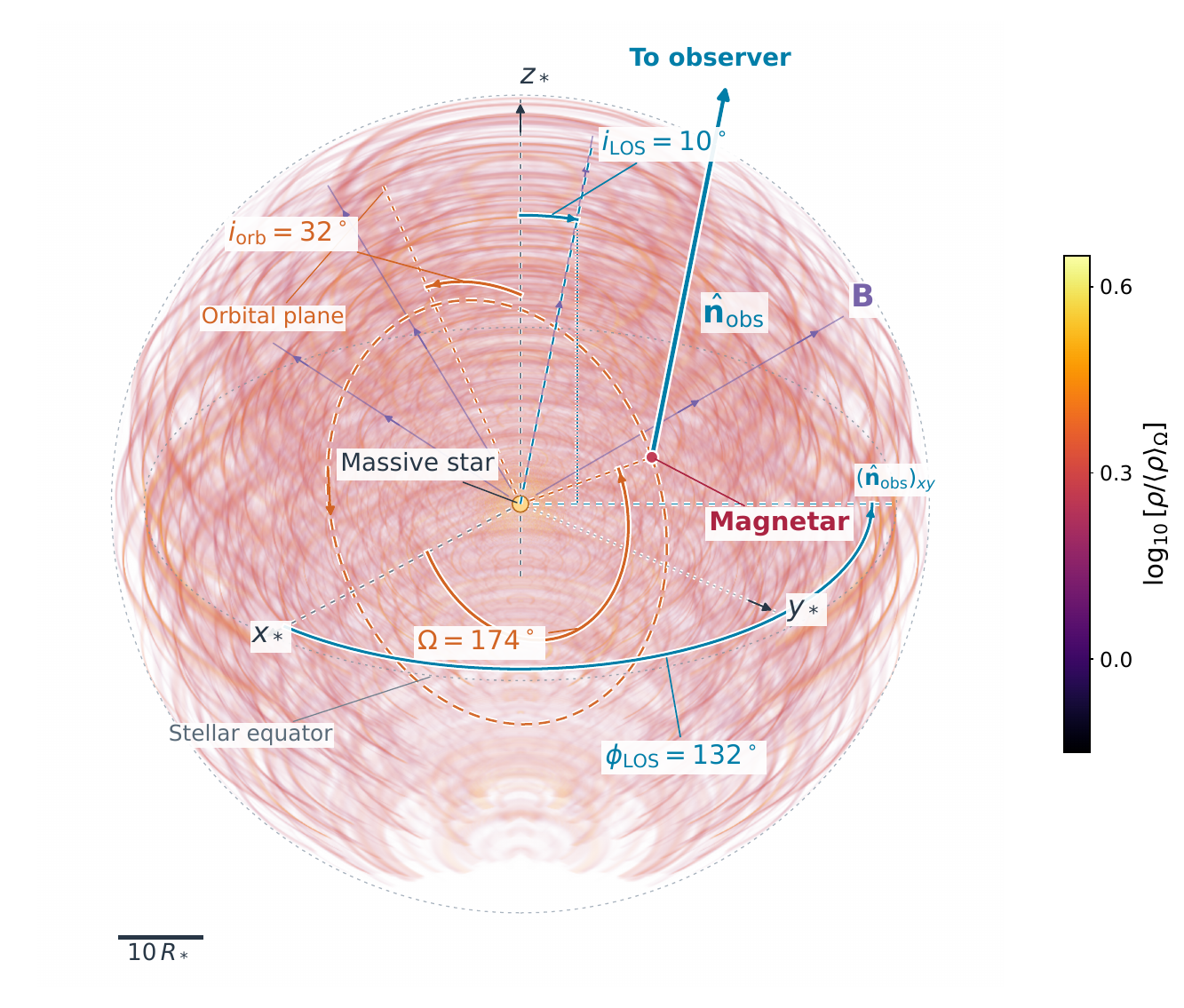}
	\caption{
    \textbf{Three-dimensional wind reconstruction and geometry used to calculate the synthetic RM in Figure~\ref{fig:rm_timescales}b.}
    The axisymmetric inner- and outer-wind HD snapshots are revolved about the stellar symmetry axis, $z_*$, to construct the static three-dimensional density field. Colors show $\log_{10}[\rho/\langle\rho\rangle_\Omega]$, where $\langle\rho\rangle_\Omega$ is the solid-angle-weighted mean density at each radius.
    Purple arrows indicate the imposed radial magnetic field, $\mathbf{B}=5\,{\rm G}\,(R_*/r)^2\hat{\mathbf{r}}$.
    The orange dashed curve shows the orbit with $P=200~{\rm d}$ and $e=0.15$; the magnetar is displayed at periastron, $r=22.74R_*$.
    The solid blue ray points toward the observer, and dashed blue lines indicate the corresponding direction and its projection onto the stellar equator.
    Blue arcs mark the original viewing parameters: $i_{\rm LOS}=10^\circ$, measured from $+z_*$, and $\phi_{\rm LOS}=132^\circ$, measured in the stellar equator from $+x_*$ toward $+y_*$.
    Orange arcs mark $i_{\rm orb}=32^\circ$, the angle between $+z_*$ and the orbital plane, and $\Omega=174^\circ$, measured within the orbital plane from $+x_*$ to the periastron direction. These definitions follow the adopted calculation convention.
    The displayed density extends to $50R_*$; the RM calculation includes the full density field and the prescribed extrapolated wind beyond this radius. The magnetar marker is enlarged for visibility.
    }\label{fig:wind_rm_geometry}
\end{figure}

For Fig.~\ref{fig:rm_timescales}b, we select representative snapshots of the inner and outer axisymmetric winds and hold their density distributions fixed. Here, we focus on RM variations driven by orbital motion and the changing line-of-sight geometry, while neglecting intrinsic wind evolution and advection, as these effects cannot be consistently modeled using the selected static wind snapshots. Rotating these density distributions about the stellar symmetry axis supplies the three-dimensional wind sampled by the orbiting source as shown in Figure~\ref{fig:wind_rm_geometry}. We adopt $M_*=50M_\odot$, a compact-object mass of $1.4M_\odot$, $P=200~{\rm d}$ and $e=0.15$, with the semi-major axis determined by Kepler's law. The orbital orientation parameters are $i_{\rm orb}=32^\circ$ and $\Omega=174^\circ$ in the code convention: the initially equatorial orbit is rotated by $\Omega$ about the $z$ axis and then by $i_{\rm orb}-90^\circ=-58^\circ$ about the $x$ axis. The direction of observer has polar angle $10^\circ$ from $+z$ and azimuth $132^\circ$. Two orbital cycles are shown, with the changing ray origin sampling the same static density field throughout.

For Fig.~\ref{fig:rm_timescales}d, we sample successive equatorial HD snapshots with a source on a prograde circular orbit of radius $r_{\rm p}=1.7R_*$. We adopt a shorter orbital period than the 200-day case because, at the 29.9-s snapshot cadence, the much smaller orbital angular displacement associated with a 200-day period would require substantially finer angular resolution to resolve, motivating our choice of a 3.203-day orbit for this calculation. Using the same stellar and compact-object masses as above, the orbital angular frequency is $\omega_{\rm orb}=[G(M_*+M_{\rm co})/r_{\rm p}^3]^{1/2}$, giving $P_{\rm orb}=3.203~{\rm d}$. The source azimuth evolves as $\phi_{\rm p}(t)=\pi/2+\omega_{\rm orb}t$. The direction of observer remains fixed at azimuth $20^\circ$, so each ray follows $\mathbf x(l,t)=\mathbf x_{\rm p}(t)+l(\cos20^\circ,\sin20^\circ)$. The resulting RM therefore includes both wind evolution and advection, already present in the successive HD snapshots, and the orbital displacement of the source. The cadence is approximately $29.9~{\rm s}$. The inner ($1$--$6R_*$) and outer ($6$--$50R_*$) runs are each assigned $t=0$ at their first saved output and the same initial orbital phase. The outer RM series is interpolated onto the inner time grid and added before normalization. This remains an illustrative sum of separate runs, rather than a synchronized evolution of the full domain.

\clearpage

\section{\textbf{Catalog of Significant Subsecond RM Variations}}\label{app:pairs}

\begingroup
\setlength{\tabcolsep}{3pt}
\renewcommand{\arraystretch}{1.0}
\footnotesize
\begin{longtable}{@{}rlrrrrr@{}}
\caption{\textbf{Significant subsecond RM differences between adjacent bursts.}
Each pair occupies two rows in chronological order. The first row gives the separation, signed RM difference and significance for the pair.}
\label{tab:rm_subsecond_pairs}\\
\hline
Pair & Burst & MJD & $\mathrm{RM}\pm\sigma$ & $\Delta t$ & $\Delta\mathrm{RM}$ & $Z$ \\
 & & & (rad m$^{-2}$) & (ms) & (rad m$^{-2}$) & \\
\hline
\endfirsthead
\multicolumn{7}{@{}l}{\textbf{Table \thetable\ (continued)}}\\
\hline
Pair & Burst & MJD & $\mathrm{RM}\pm\sigma$ & $\Delta t$ & $\Delta\mathrm{RM}$ & $Z$ \\
 & & & (rad m$^{-2}$) & (ms) & (rad m$^{-2}$) & \\
\hline
\endhead
\hline
\multicolumn{7}{r@{}}{\textit{Continued on next page}}\\
\endfoot
\hline
\endlastfoot
\multicolumn{7}{@{}l}{\textbf{FRB 20201124A} (39 pairs, Nos.~1--39)}\\*
1 & 25 & 59308.36733551 & $-657.392\pm 1.297$ & 38.880 & $+5.5830$ & $3.434$ \\*
 & 26 & 59308.36733596 & $-651.809\pm 0.98$ & & & \\[2pt]
2 & 152 & 59312.32116420 & $-601.747\pm 0.466$ & 121.824 & $+11.0750$ & $3.448$ \\*
 & 153 & 59312.32116561 & $-590.672\pm 3.178$ & & & \\[2pt]
3 & 176 & 59313.33316220 & $-585.625\pm 0.63$ & 64.800 & $-14.4960$ & $11.197$ \\*
 & 177 & 59313.33316295 & $-600.121\pm 1.131$ & & & \\[2pt]
4 & 180 & 59313.33455910 & $-607.529\pm 0.467$ & 49.248 & $+16.5370$ & $23.041$ \\*
 & 181 & 59313.33455967 & $-590.992\pm 0.545$ & & & \\[2pt]
5 & 192 & 59313.34641926 & $-628.71\pm 9.662$ & 56.160 & $+31.1360$ & $3.122$ \\*
 & 193 & 59313.34641991 & $-597.574\pm 2.476$ & & & \\[2pt]
6 & 218 & 59313.36653867 & $-592.731\pm 1.205$ & 160.704 & $-26.6070$ & $12.839$ \\*
 & 219 & 59313.36654053 & $-619.338\pm 1.686$ & & & \\[2pt]
7 & 245 & 59313.40486310 & $-616.302\pm 1.223$ & 44.064 & $+10.6590$ & $3.588$ \\*
 & 246 & 59313.40486361 & $-605.643\pm 2.707$ & & & \\[2pt]
8 & 275 & 59314.34455929 & $-608.64\pm 0.405$ & 38.880 & $+5.7740$ & $8.335$ \\*
 & 276 & 59314.34455974 & $-602.866\pm 0.562$ & & & \\[2pt]
9 & 303 & 59314.36700038 & $-613.588\pm 1.535$ & 36.288 & $-7.1220$ & $4.379$ \\*
 & 304 & 59314.36700080 & $-620.71\pm 0.537$ & & & \\[2pt]
10 & 366 & 59315.32809877 & $-654.715\pm 0.343$ & 165.024 & $-26.6480$ & $18.388$ \\*
 & 367 & 59315.32810068 & $-681.363\pm 1.408$ & & & \\[2pt]
11 & 383 & 59315.34000556 & $-701.105\pm 0.169$ & 118.368 & $+17.8000$ & $28.822$ \\*
 & 384 & 59315.34000693 & $-683.305\pm 0.594$ & & & \\[2pt]
12 & 390 & 59315.34386183 & $-683.752\pm 1.347$ & 26.784 & $-17.7820$ & $7.989$ \\*
 & 391 & 59315.34386214 & $-701.534\pm 1.772$ & & & \\[2pt]
13 & 453 & 59315.39847464 & $-674.384\pm 2.351$ & 33.696 & $+8.1460$ & $3.459$ \\*
 & 454 & 59315.39847503 & $-666.238\pm 0.137$ & & & \\[2pt]
14 & 479 & 59316.33894059 & $-732.899\pm 0.252$ & 88.992 & $+24.7250$ & $15.785$ \\*
 & 480 & 59316.33894162 & $-708.174\pm 1.546$ & & & \\[2pt]
15 & 487 & 59316.34563001 & $-709.461\pm 0.194$ & 84.672 & $+2.0780$ & $5.344$ \\*
 & 488 & 59316.34563099 & $-707.383\pm 0.337$ & & & \\[2pt]
16 & 576 & 59318.38409043 & $-615.546\pm 0.391$ & 740.448 & $+112.2810$ & $267.187$ \\*
 & 577 & 59318.38409900 & $-503.265\pm 0.154$ & & & \\[2pt]
17 & 601 & 59319.33095397 & $-496.16\pm 0.19$ & 37.152 & $+46.0460$ & $222.934$ \\*
 & 602 & 59319.33095440 & $-450.114\pm 0.081$ & & & \\[2pt]
18 & 603 & 59319.33164755 & $-456.612\pm 1.05$ & 62.208 & $+5.1180$ & $4.575$ \\*
 & 604 & 59319.33164827 & $-451.494\pm 0.386$ & & & \\[2pt]
19 & 661 & 59320.26033214 & $-532.454\pm 2.979$ & 25.920 & $+15.0180$ & $4.985$ \\*
 & 662 & 59320.26033244 & $-517.436\pm 0.447$ & & & \\[2pt]
20 & 701 & 59321.23541569 & $-464.84\pm 0.643$ & 61.344 & $+6.5050$ & $4.008$ \\*
 & 702 & 59321.23541640 & $-458.335\pm 1.49$ & & & \\[2pt]
21 & 833 & 59323.35845128 & $-452.022\pm 1.299$ & 46.656 & $+7.0540$ & $5.258$ \\*
 & 834 & 59323.35845182 & $-444.968\pm 0.335$ & & & \\[2pt]
22 & 882 & 59324.39426275 & $-400.548\pm 0.974$ & 83.808 & $-30.9070$ & $12.503$ \\*
 & 883 & 59324.39426372 & $-431.455\pm 2.272$ & & & \\[2pt]
23 & 916 & 59325.32860479 & $-528.396\pm 1.239$ & 77.760 & $+25.6420$ & $10.359$ \\*
 & 917 & 59325.32860569 & $-502.754\pm 2.143$ & & & \\[2pt]
24 & 993 & 59326.35197838 & $-520.713\pm 2.091$ & 41.472 & $+87.5510$ & $15.723$ \\*
 & 994 & 59326.35197886 & $-433.162\pm 5.161$ & & & \\[2pt]
25 & 1024 & 59327.27311262 & $-401.951\pm 0.695$ & 67.392 & $+10.0730$ & $14.272$ \\*
 & 1025 & 59327.27311340 & $-391.878\pm 0.123$ & & & \\[2pt]
26 & 1025 & 59327.27311340 & $-391.878\pm 0.123$ & 54.432 & $+14.8530$ & $14.655$ \\*
 & 1026 & 59327.27311403 & $-377.025\pm 1.006$ & & & \\[2pt]
27 & 1027 & 59327.27502935 & $-393.099\pm 0.371$ & 224.640 & $-23.0850$ & $42.314$ \\*
 & 1028 & 59327.27503195 & $-416.184\pm 0.4$ & & & \\[2pt]
28 & 1084 & 59328.36315994 & $-479.77\pm 0.403$ & 217.728 & $+76.6120$ & $175.930$ \\*
 & 1085 & 59328.36316246 & $-403.158\pm 0.165$ & & & \\[2pt]
29 & 1100 & 59328.40061447 & $-505.433\pm 0.294$ & 183.168 & $+16.2820$ & $33.013$ \\*
 & 1101 & 59328.40061659 & $-489.151\pm 0.396$ & & & \\[2pt]
30 & 1145 & 59329.43629680 & $-603.59\pm 2.448$ & 59.616 & $+47.5500$ & $18.915$ \\*
 & 1146 & 59329.43629749 & $-556.04\pm 0.572$ & & & \\[2pt]
31 & 1364 & 59337.22246539 & $-763.04\pm 1.138$ & 21.600 & $-7.4160$ & $5.566$ \\*
 & 1365 & 59337.22246564 & $-770.456\pm 0.693$ & & & \\[2pt]
32 & 1422 & 59338.28841056 & $-642.727\pm 1.92$ & 30.240 & $+9.9760$ & $5.176$ \\*
 & 1423 & 59338.28841091 & $-632.751\pm 0.168$ & & & \\[2pt]
33 & 1436 & 59339.26882189 & $-635.517\pm 0.315$ & 58.752 & $-6.9720$ & $15.429$ \\*
 & 1437 & 59339.26882257 & $-642.489\pm 0.324$ & & & \\[2pt]
34 & 1464 & 59340.28999770 & $-385.874\pm 0.268$ & 82.080 & $-60.6070$ & $127.411$ \\*
 & 1465 & 59340.28999865 & $-446.481\pm 0.393$ & & & \\[2pt]
35 & 1577 & 59348.23223716 & $-593.099\pm 0.417$ & 42.336 & $+2.0520$ & $3.976$ \\*
 & 1578 & 59348.23223765 & $-591.047\pm 0.304$ & & & \\[2pt]
36 & 1592 & 59348.27893755 & $-589.019\pm 0.591$ & 42.336 & $-4.2350$ & $6.306$ \\*
 & 1593 & 59348.27893804 & $-593.254\pm 0.319$ & & & \\[2pt]
37 & 1593 & 59348.27893804 & $-593.254\pm 0.319$ & 89.856 & $+5.9840$ & $7.679$ \\*
 & 1594 & 59348.27893908 & $-587.27\pm 0.711$ & & & \\[2pt]
38 & 1815 & 59357.13927858 & $-585.527\pm 5.52$ & 39.744 & $-18.0470$ & $3.205$ \\*
 & 1816 & 59357.13927904 & $-603.574\pm 1.112$ & & & \\[2pt]
39 & 1842 & 59360.13427267 & $-606.745\pm 1.078$ & 118.368 & $+13.3910$ & $5.346$ \\*
 & 1843 & 59360.13427404 & $-593.354\pm 2.261$ & & & \\[2pt]
\hline
\multicolumn{7}{@{}l}{\textbf{FRB 20220529A} (3 pairs, Nos.~40--42)}\\*
40 & B329 & 59812.8515285 & $-17.4316\pm 8.4$ & 501.120 & $-136.3824$ & $7.377$ \\*
 & B330 & 59812.8515343 & $-153.814\pm 16.47$ & & & \\[2pt]
41 & B333 & 59812.8561526 & $-54.3241\pm 46.97$ & 630.720 & $-233.2539$ & $4.348$ \\*
 & B334 & 59812.8561599 & $-287.578\pm 25.92$ & & & \\[2pt]
42 & B1023 & 60022.1954513 & $102.83\pm 18.31$ & 138.240 & $-65.6852$ & $3.526$ \\*
 & B1024 & 60022.1954529 & $37.1448\pm 3.44$ & & & \\[2pt]
\hline
\multicolumn{7}{@{}l}{\textbf{FRB 20240114A} (246 pairs, Nos.~43--288)}\\*
43 & B00137 & 60374.19075768 & $346.5\pm 0.2$ & 25.920 & $+1.0000$ & $3.536$ \\*
 & B00138 & 60374.19075798 & $347.5\pm 0.2$ & & & \\[2pt]
44 & B00143 & 60374.19129335 & $357.5\pm 0.5$ & 25.056 & $-5.0000$ & $9.806$ \\*
 & B00144 & 60374.19129364 & $352.5\pm 0.1$ & & & \\[2pt]
45 & B00144 & 60374.19129364 & $352.5\pm 0.1$ & 30.240 & $+9.0000$ & $4.281$ \\*
 & B00145 & 60374.19129399 & $361.5\pm 2.1$ & & & \\[2pt]
46 & B00173 & 60374.19380624 & $360.5\pm 0.2$ & 880.416 & $-11.0000$ & $9.839$ \\*
 & B00174 & 60374.19381643 & $349.5\pm 1.1$ & & & \\[2pt]
47 & B00201 & 60374.1962374 & $347.5\pm 0.5$ & 534.816 & $+2.0000$ & $3.922$ \\*
 & B00202 & 60374.19624359 & $349.5\pm 0.1$ & & & \\[2pt]
48 & B00202 & 60374.19624359 & $349.5\pm 0.1$ & 31.968 & $+3.0000$ & $4.932$ \\*
 & B00203 & 60374.19624396 & $352.5\pm 0.6$ & & & \\[2pt]
49 & B00214 & 60374.1971278 & $355.5\pm 1.1$ & 24.192 & $+4.0000$ & $3.578$ \\*
 & B00215 & 60374.19712808 & $359.5\pm 0.2$ & & & \\[2pt]
50 & B00250 & 60374.20013704 & $349.5\pm 0.4$ & 119.232 & $-5.0000$ & $3.676$ \\*
 & B00251 & 60374.20013842 & $344.5\pm 1.3$ & & & \\[2pt]
51 & B00255 & 60374.20053928 & $353.5\pm 0.3$ & 19.872 & $-11.0000$ & $30.509$ \\*
 & B00256 & 60374.20053951 & $342.5\pm 0.2$ & & & \\[2pt]
52 & B00285 & 60374.20367898 & $356.5\pm 0.1$ & 19.008 & $-6.0000$ & $4.602$ \\*
 & B00286 & 60374.2036792 & $350.5\pm 1.3$ & & & \\[2pt]
53 & B00302 & 60374.20652676 & $350.5\pm 1.7$ & 234.144 & $+8.0000$ & $3.048$ \\*
 & B00303 & 60374.20652947 & $358.5\pm 2$ & & & \\[2pt]
54 & B00306 & 60374.2065977 & $346.5\pm 0.1$ & 14.688 & $+1.0000$ & $7.071$ \\*
 & B00307 & 60374.20659787 & $347.5\pm 0.1$ & & & \\[2pt]
55 & B00354 & 60375.13779389 & $353.5\pm 0.5$ & 63.072 & $+3.0000$ & $3.841$ \\*
 & B00355 & 60375.13779462 & $356.5\pm 0.6$ & & & \\[2pt]
56 & B00445 & 60375.14679908 & $372.5\pm 0.1$ & 170.208 & $-19.0000$ & $84.971$ \\*
 & B00447 & 60375.14680105 & $353.5\pm 0.2$ & & & \\[2pt]
57 & B00476 & 60375.15013511 & $356.5\pm 0.1$ & 6.048 & $-1.0000$ & $7.071$ \\*
 & B00477 & 60375.15013518 & $355.5\pm 0.1$ & & & \\[2pt]
58 & B00487 & 60375.1513731 & $359.5\pm 0.4$ & 39.744 & $-4.0000$ & $4.061$ \\*
 & B00488 & 60375.15137356 & $355.5\pm 0.9$ & & & \\[2pt]
59 & B00500 & 60375.15264247 & $349.5\pm 0.7$ & 105.408 & $+17.0000$ & $5.518$ \\*
 & B00501 & 60375.15264369 & $366.5\pm 3$ & & & \\[2pt]
60 & B00541 & 60375.15620783 & $355.5\pm 0.2$ & 25.056 & $-1.0000$ & $3.536$ \\*
 & B00542 & 60375.15620812 & $354.5\pm 0.2$ & & & \\[2pt]
61 & B00552 & 60375.15736166 & $358.5\pm 0.2$ & 681.696 & $-8.0000$ & $12.649$ \\*
 & B00553 & 60375.15736955 & $350.5\pm 0.6$ & & & \\[2pt]
62 & B00580 & 60375.15943975 & $355.5\pm 2$ & 827.712 & $+15.0000$ & $7.491$ \\*
 & B00581 & 60375.15944933 & $370.5\pm 0.1$ & & & \\[2pt]
63 & B00581 & 60375.15944933 & $370.5\pm 0.1$ & 16.416 & $-13.0000$ & $41.110$ \\*
 & B00582 & 60375.15944952 & $357.5\pm 0.3$ & & & \\[2pt]
64 & B00618 & 60375.16248023 & $340.5\pm 0.8$ & 10.368 & $+15.0000$ & $6.675$ \\*
 & B00619 & 60375.16248035 & $355.5\pm 2.1$ & & & \\[2pt]
65 & B00658 & 60375.16642157 & $356.5\pm 1$ & 19.872 & $-5.0000$ & $3.536$ \\*
 & B00659 & 60375.1664218 & $351.5\pm 1$ & & & \\[2pt]
66 & B00670 & 60375.16694903 & $362.5\pm 1.2$ & 34.560 & $-8.0000$ & $4.914$ \\*
 & B00671 & 60375.16694943 & $354.5\pm 1.1$ & & & \\[2pt]
67 & B00709 & 60375.169774 & $349.5\pm 0.5$ & 50.976 & $+7.0000$ & $10.932$ \\*
 & B00710 & 60375.16977459 & $356.5\pm 0.4$ & & & \\[2pt]
68 & B00732 & 60375.17133547 & $359.5\pm 0.3$ & 54.432 & $+4.0000$ & $4.682$ \\*
 & B00733 & 60375.1713361 & $363.5\pm 0.8$ & & & \\[2pt]
69 & B00735 & 60375.17155307 & $354.5\pm 0.2$ & 46.656 & $+16.0000$ & $4.990$ \\*
 & B00736 & 60375.17155361 & $370.5\pm 3.2$ & & & \\[2pt]
70 & B00747 & 60375.17294023 & $362.5\pm 0.1$ & 7.776 & $-4.0000$ & $4.961$ \\*
 & B00748 & 60375.17294032 & $358.5\pm 0.8$ & & & \\[2pt]
71 & B00784 & 60375.17768939 & $350.5\pm 3.2$ & 83.808 & $+15.0000$ & $4.294$ \\*
 & B00786 & 60375.17769036 & $365.5\pm 1.4$ & & & \\[2pt]
72 & B00809 & 60375.17934304 & $357.5\pm 1.1$ & 16.416 & $-9.0000$ & $4.635$ \\*
 & B00810 & 60375.17934323 & $348.5\pm 1.6$ & & & \\[2pt]
73 & B00849 & 60375.18124824 & $362.5\pm 0.1$ & 30.240 & $-7.0000$ & $8.682$ \\*
 & B00850 & 60375.18124859 & $355.5\pm 0.8$ & & & \\[2pt]
74 & B00883 & 60375.18385168 & $361.5\pm 0.3$ & 268.704 & $-6.0000$ & $16.641$ \\*
 & B00884 & 60375.18385479 & $355.5\pm 0.2$ & & & \\[2pt]
75 & B00935 & 60375.18880657 & $357.5\pm 0.8$ & 819.936 & $+7.0000$ & $7.000$ \\*
 & B00936 & 60375.18881606 & $364.5\pm 0.6$ & & & \\[2pt]
76 & B00974 & 60375.19191483 & $364.5\pm 1.4$ & 42.336 & $-8.0000$ & $5.657$ \\*
 & B00975 & 60375.19191532 & $356.5\pm 0.2$ & & & \\[2pt]
77 & B01048 & 60375.19831802 & $363.5\pm 0.5$ & 10.368 & $+3.0000$ & $5.883$ \\*
 & B01049 & 60375.19831814 & $366.5\pm 0.1$ & & & \\[2pt]
78 & B01051 & 60375.1984756 & $362.5\pm 1.6$ & 41.472 & $-6.0000$ & $3.268$ \\*
 & B01052 & 60375.19847608 & $356.5\pm 0.9$ & & & \\[2pt]
79 & B01059 & 60375.19941394 & $357.5\pm 0.4$ & 44.064 & $+4.0000$ & $9.701$ \\*
 & B01060 & 60375.19941445 & $361.5\pm 0.1$ & & & \\[2pt]
80 & B01081 & 60375.20199924 & $357.5\pm 1$ & 44.064 & $+8.0000$ & $3.885$ \\*
 & B01082 & 60375.20199975 & $365.5\pm 1.8$ & & & \\[2pt]
81 & B01179 & 60375.21048815 & $357.5\pm 0.8$ & 15.552 & $+7.0000$ & $8.489$ \\*
 & B01180 & 60375.21048833 & $364.5\pm 0.2$ & & & \\[2pt]
82 & B01271 & 60376.10525851 & $361.5\pm 2.9$ & 91.584 & $-14.0000$ & $4.102$ \\*
 & B01273 & 60376.10525957 & $347.5\pm 1.8$ & & & \\[2pt]
83 & B01430 & 60376.11808919 & $355.5\pm 0.4$ & 108.864 & $-9.0000$ & $5.797$ \\*
 & B01431 & 60376.11809045 & $346.5\pm 1.5$ & & & \\[2pt]
84 & B01532 & 60376.12545373 & $358.5\pm 0.4$ & 172.800 & $-12.0000$ & $6.180$ \\*
 & B01533 & 60376.12545573 & $346.5\pm 1.9$ & & & \\[2pt]
85 & B01648 & 60376.13645444 & $349.5\pm 0.2$ & 38.880 & $+10.0000$ & $3.440$ \\*
 & B01649 & 60376.13645489 & $359.5\pm 2.9$ & & & \\[2pt]
86 & B01831 & 60376.15245318 & $356.5\pm 0.6$ & 14.688 & $-3.0000$ & $3.841$ \\*
 & B01832 & 60376.15245335 & $353.5\pm 0.5$ & & & \\[2pt]
87 & B01859 & 60376.1542095 & $338.5\pm 2$ & 707.616 & $+17.0000$ & $5.718$ \\*
 & B01861 & 60376.15421769 & $355.5\pm 2.2$ & & & \\[2pt]
88 & B01936 & 60376.15930079 & $357.5\pm 0.1$ & 24.192 & $-3.0000$ & $5.883$ \\*
 & B01937 & 60376.15930107 & $354.5\pm 0.5$ & & & \\[2pt]
89 & B01984 & 60376.1631867 & $355.5\pm 2.1$ & 73.440 & $-15.0000$ & $3.919$ \\*
 & B01985 & 60376.16318755 & $340.5\pm 3.2$ & & & \\[2pt]
90 & B02018 & 60376.16609899 & $346.5\pm 0.5$ & 59.616 & $-4.0000$ & $3.885$ \\*
 & B02019 & 60376.16609968 & $342.5\pm 0.9$ & & & \\[2pt]
91 & B02033 & 60376.16770766 & $346.5\pm 0.8$ & 184.896 & $+11.0000$ & $4.191$ \\*
 & B02034 & 60376.1677098 & $357.5\pm 2.5$ & & & \\[2pt]
92 & B02091 & 60376.17306593 & $346.5\pm 1.1$ & 154.656 & $+11.0000$ & $6.757$ \\*
 & B02092 & 60376.17306772 & $357.5\pm 1.2$ & & & \\[2pt]
93 & B02110 & 60376.17436921 & $351.5\pm 1.1$ & 764.640 & $+5.0000$ & $4.272$ \\*
 & B02111 & 60376.17437806 & $356.5\pm 0.4$ & & & \\[2pt]
94 & B02152 & 60376.17818611 & $350.5\pm 0.4$ & 59.616 & $-3.0000$ & $7.276$ \\*
 & B02153 & 60376.1781868 & $347.5\pm 0.1$ & & & \\[2pt]
95 & B02224 & 60377.19390346 & $341.5\pm 4.1$ & 160.704 & $+13.0000$ & $3.156$ \\*
 & B02225 & 60377.19390532 & $354.5\pm 0.4$ & & & \\[2pt]
96 & B02254 & 60377.19535188 & $354.5\pm 0.9$ & 639.360 & $-11.0000$ & $6.957$ \\*
 & B02255 & 60377.19535928 & $343.5\pm 1.3$ & & & \\[2pt]
97 & B02255 & 60377.19535928 & $343.5\pm 1.3$ & 11.232 & $+12.0000$ & $8.127$ \\*
 & B02256 & 60377.19535941 & $355.5\pm 0.7$ & & & \\[2pt]
98 & B02311 & 60377.19862038 & $401.5\pm 2.4$ & 15.552 & $-44.0000$ & $18.084$ \\*
 & B02312 & 60377.19862056 & $357.5\pm 0.4$ & & & \\[2pt]
99 & B02344 & 60377.20039098 & $347.5\pm 0.8$ & 376.704 & $+6.0000$ & $7.022$ \\*
 & B02346 & 60377.20039534 & $353.5\pm 0.3$ & & & \\[2pt]
100 & B02643 & 60378.19836625 & $369.5\pm 1.5$ & 204.768 & $-14.0000$ & $8.666$ \\*
 & B02647 & 60378.19836862 & $355.5\pm 0.6$ & & & \\[2pt]
101 & B02665 & 60378.19974492 & $353.5\pm 0.2$ & 109.728 & $+1.0000$ & $3.536$ \\*
 & B02670 & 60378.19974619 & $354.5\pm 0.2$ & & & \\[2pt]
102 & B02692 & 60378.2012108 & $350.5\pm 1.5$ & 321.408 & $+12.0000$ & $5.472$ \\*
 & B02694 & 60378.20121452 & $362.5\pm 1.6$ & & & \\[2pt]
103 & B02705 & 60378.20180138 & $355.5\pm 0.4$ & 28.512 & $-3.0000$ & $3.354$ \\*
 & B02706 & 60378.20180171 & $352.5\pm 0.8$ & & & \\[2pt]
104 & B02733 & 60378.20409766 & $335.5\pm 2.3$ & 53.568 & $+11.0000$ & $3.609$ \\*
 & B02734 & 60378.20409828 & $346.5\pm 2$ & & & \\[2pt]
105 & B02760 & 60379.20091298 & $367.5\pm 0.6$ & 780.192 & $-4.0000$ & $3.430$ \\*
 & B02761 & 60379.20092201 & $363.5\pm 1$ & & & \\[2pt]
106 & B02804 & 60379.20375048 & $365.5\pm 0.5$ & 515.808 & $-3.0000$ & $4.243$ \\*
 & B02806 & 60379.20375645 & $362.5\pm 0.5$ & & & \\[2pt]
107 & B02821 & 60379.20481105 & $362.5\pm 0.3$ & 23.328 & $+11.0000$ & $5.185$ \\*
 & B02822 & 60379.20481132 & $373.5\pm 2.1$ & & & \\[2pt]
108 & B02901 & 60379.20982629 & $375.5\pm 0.2$ & 12.096 & $-8.0000$ & $10.989$ \\*
 & B02902 & 60379.20982643 & $367.5\pm 0.7$ & & & \\[2pt]
109 & B02915 & 60379.21044575 & $359.5\pm 0.3$ & 25.920 & $+8.0000$ & $9.363$ \\*
 & B02916 & 60379.21044605 & $367.5\pm 0.8$ & & & \\[2pt]
110 & B02920 & 60379.2108554 & $365.5\pm 0.1$ & 24.192 & $+1.0000$ & $7.071$ \\*
 & B02921 & 60379.21085568 & $366.5\pm 0.1$ & & & \\[2pt]
111 & B02941 & 60379.21212637 & $369.5\pm 0.9$ & 174.528 & $-5.0000$ & $3.518$ \\*
 & B02943 & 60379.21212839 & $364.5\pm 1.1$ & & & \\[2pt]
112 & B02945 & 60379.21233261 & $380.5\pm 3.7$ & 154.656 & $-15.0000$ & $4.041$ \\*
 & B02947 & 60379.2123344 & $365.5\pm 0.3$ & & & \\[2pt]
113 & B02973 & 60379.2150212 & $369.5\pm 1.2$ & 897.696 & $-6.0000$ & $3.536$ \\*
 & B02974 & 60379.21503159 & $363.5\pm 1.2$ & & & \\[2pt]
114 & B03121 & 60380.15870824 & $365.5\pm 3.8$ & 40.608 & $-22.0000$ & $5.634$ \\*
 & B03122 & 60380.15870871 & $343.5\pm 0.9$ & & & \\[2pt]
115 & B03153 & 60380.16036523 & $367.5\pm 0.5$ & 125.280 & $-5.0000$ & $5.812$ \\*
 & B03155 & 60380.16036668 & $362.5\pm 0.7$ & & & \\[2pt]
116 & B03221 & 60380.16408509 & $367.5\pm 0.8$ & 165.024 & $+4.0000$ & $3.322$ \\*
 & B03222 & 60380.164087 & $371.5\pm 0.9$ & & & \\[2pt]
117 & B03263 & 60380.16743751 & $372.5\pm 0.6$ & 81.216 & $-11.0000$ & $8.199$ \\*
 & B03264 & 60380.16743845 & $361.5\pm 1.2$ & & & \\[2pt]
118 & B03267 & 60380.16757416 & $352.5\pm 1.6$ & 112.320 & $+14.0000$ & $8.352$ \\*
 & B03269 & 60380.16757546 & $366.5\pm 0.5$ & & & \\[2pt]
119 & B03269 & 60380.16757546 & $366.5\pm 0.5$ & 137.376 & $-5.0000$ & $4.472$ \\*
 & B03270 & 60380.16757705 & $361.5\pm 1$ & & & \\[2pt]
120 & B03290 & 60380.16814281 & $375.5\pm 2.4$ & 28.512 & $-16.0000$ & $5.121$ \\*
 & B03291 & 60380.16814314 & $359.5\pm 2$ & & & \\[2pt]
121 & B03309 & 60380.16908002 & $360.5\pm 3.2$ & 151.200 & $+10.0000$ & $3.053$ \\*
 & B03310 & 60380.16908177 & $370.5\pm 0.7$ & & & \\[2pt]
122 & B03413 & 60380.17535653 & $372.5\pm 1.2$ & 18.144 & $-8.0000$ & $6.576$ \\*
 & B03414 & 60380.17535674 & $364.5\pm 0.2$ & & & \\[2pt]
123 & B03424 & 60380.17558887 & $362.5\pm 1.1$ & 152.928 & $+7.0000$ & $5.369$ \\*
 & B03425 & 60380.17559064 & $369.5\pm 0.7$ & & & \\[2pt]
124 & B03537 & 60380.18295826 & $361.5\pm 0.5$ & 456.192 & $+3.0000$ & $3.841$ \\*
 & B03539 & 60380.18296354 & $364.5\pm 0.6$ & & & \\[2pt]
125 & B03543 & 60380.18349357 & $369.5\pm 1.1$ & 662.688 & $-20.0000$ & $3.034$ \\*
 & B03545 & 60380.18350124 & $349.5\pm 6.5$ & & & \\[2pt]
126 & B03549 & 60380.18361445 & $359.5\pm 0.4$ & 19.872 & $+6.0000$ & $3.436$ \\*
 & B03550 & 60380.18361468 & $365.5\pm 1.7$ & & & \\[2pt]
127 & B03592 & 60380.18525292 & $367.5\pm 2$ & 38.016 & $+21.0000$ & $3.423$ \\*
 & B03593 & 60380.18525336 & $388.5\pm 5.8$ & & & \\[2pt]
128 & B03628 & 60380.18759792 & $376.5\pm 1.5$ & 10.368 & $-12.0000$ & $6.046$ \\*
 & B03629 & 60380.18759804 & $364.5\pm 1.3$ & & & \\[2pt]
129 & B03671 & 60380.18933615 & $371.5\pm 0.3$ & 41.472 & $-7.0000$ & $9.191$ \\*
 & B03672 & 60380.18933663 & $364.5\pm 0.7$ & & & \\[2pt]
130 & B03782 & 60381.0410527 & $353.5\pm 0.2$ & 619.488 & $+13.0000$ & $24.140$ \\*
 & B03783 & 60381.04105987 & $366.5\pm 0.5$ & & & \\[2pt]
131 & B03853 & 60381.04594549 & $352.5\pm 1.5$ & 131.328 & $+7.0000$ & $3.883$ \\*
 & B03854 & 60381.04594701 & $359.5\pm 1$ & & & \\[2pt]
132 & B03888 & 60381.04758538 & $359.5\pm 0.3$ & 366.336 & $+3.0000$ & $4.472$ \\*
 & B03891 & 60381.04758962 & $362.5\pm 0.6$ & & & \\[2pt]
133 & B03897 & 60381.04784115 & $385.5\pm 0.4$ & 108.000 & $-24.0000$ & $24.368$ \\*
 & B03898 & 60381.0478424 & $361.5\pm 0.9$ & & & \\[2pt]
134 & B03905 & 60381.04815765 & $364.5\pm 1.7$ & 32.832 & $-9.0000$ & $3.147$ \\*
 & B03906 & 60381.04815803 & $355.5\pm 2.3$ & & & \\[2pt]
135 & B03913 & 60381.04901715 & $359.5\pm 1.7$ & 152.064 & $+7.0000$ & $3.950$ \\*
 & B03915 & 60381.04901891 & $366.5\pm 0.5$ & & & \\[2pt]
136 & B03955 & 60381.05190297 & $363.5\pm 0.9$ & 12.096 & $+3.0000$ & $3.046$ \\*
 & B03957 & 60381.05190311 & $366.5\pm 0.4$ & & & \\[2pt]
137 & B04009 & 60381.05495134 & $364.5\pm 0.2$ & 20.736 & $-4.0000$ & $4.851$ \\*
 & B04010 & 60381.05495158 & $360.5\pm 0.8$ & & & \\[2pt]
138 & B04021 & 60381.05537557 & $350.5\pm 0.3$ & 109.728 & $+14.0000$ & $9.152$ \\*
 & B04023 & 60381.05537684 & $364.5\pm 1.5$ & & & \\[2pt]
139 & B04044 & 60381.05666073 & $362.5\pm 0.8$ & 14.688 & $+3.0000$ & $3.638$ \\*
 & B04045 & 60381.0566609 & $365.5\pm 0.2$ & & & \\[2pt]
140 & B04063 & 60381.05758854 & $364.5\pm 0.6$ & 56.160 & $-3.0000$ & $4.472$ \\*
 & B04065 & 60381.05758919 & $361.5\pm 0.3$ & & & \\[2pt]
141 & B04105 & 60381.0600749 & $359.5\pm 0.7$ & 20.736 & $+5.0000$ & $4.385$ \\*
 & B04106 & 60381.06007514 & $364.5\pm 0.9$ & & & \\[2pt]
142 & B04124 & 60381.06077012 & $364.5\pm 1.6$ & 776.736 & $-6.0000$ & $3.686$ \\*
 & B04125 & 60381.06077911 & $358.5\pm 0.3$ & & & \\[2pt]
143 & B04215 & 60381.0666535371 & $409.5\pm 0.6$ & 465.083 & $-46.0000$ & $12.604$ \\*
 & B04221 & 60381.06665892 & $363.5\pm 3.6$ & & & \\[2pt]
144 & B04269 & 60381.06962308 & $361.5\pm 0.9$ & 947.808 & $-24.0000$ & $23.311$ \\*
 & B04270 & 60381.06963405 & $337.5\pm 0.5$ & & & \\[2pt]
145 & B04331 & 60381.07225803 & $363.5\pm 0.4$ & 49.248 & $-2.0000$ & $3.123$ \\*
 & B04332 & 60381.0722586 & $361.5\pm 0.5$ & & & \\[2pt]
146 & B04339 & 60381.07318034 & $356.5\pm 0.3$ & 19.008 & $+9.0000$ & $28.460$ \\*
 & B04340 & 60381.07318056 & $365.5\pm 0.1$ & & & \\[2pt]
147 & B04397 & 60381.07577728 & $346.5\pm 1.3$ & 19.008 & $+10.0000$ & $7.180$ \\*
 & B04398 & 60381.0757775 & $356.5\pm 0.5$ & & & \\[2pt]
148 & B04446 & 60381.07875017 & $366.5\pm 1.3$ & 12.960 & $-5.0000$ & $3.049$ \\*
 & B04447 & 60381.07875032 & $361.5\pm 1$ & & & \\[2pt]
149 & B04485 & 60381.08062517 & $348.5\pm 4.4$ & 799.200 & $+19.0000$ & $3.754$ \\*
 & B04486 & 60381.08063442 & $367.5\pm 2.5$ & & & \\[2pt]
150 & B04545 & 60381.08324113 & $361.5\pm 0.8$ & 272.160 & $+4.0000$ & $4.472$ \\*
 & B04546 & 60381.08324428 & $365.5\pm 0.4$ & & & \\[2pt]
151 & B04716 & 60381.09388835 & $363.5\pm 0.5$ & 63.072 & $-2.0000$ & $3.714$ \\*
 & B04717 & 60381.09388908 & $361.5\pm 0.2$ & & & \\[2pt]
152 & B04746 & 60381.09606402 & $364.5\pm 0.8$ & 6.912 & $+4.0000$ & $3.322$ \\*
 & B04747 & 60381.0960641 & $368.5\pm 0.9$ & & & \\[2pt]
153 & B04859 & 60381.1009517 & $381.5\pm 4.3$ & 65.664 & $-20.0000$ & $4.325$ \\*
 & B04861 & 60381.10095246 & $361.5\pm 1.7$ & & & \\[2pt]
154 & B04865 & 60381.10183563 & $359.5\pm 0.4$ & 59.616 & $+5.0000$ & $7.809$ \\*
 & B04866 & 60381.10183632 & $364.5\pm 0.5$ & & & \\[2pt]
155 & B04930 & 60381.10519325 & $361.5\pm 0.3$ & 932.256 & $+11.0000$ & $5.719$ \\*
 & B04931 & 60381.10520404 & $372.5\pm 1.9$ & & & \\[2pt]
156 & B04966 & 60381.10808365 & $365.5\pm 0.5$ & 114.048 & $-7.0000$ & $13.728$ \\*
 & B04967 & 60381.10808497 & $358.5\pm 0.1$ & & & \\[2pt]
157 & B04977 & 60381.10860877 & $371.5\pm 2.2$ & 320.544 & $-12.0000$ & $5.198$ \\*
 & B04978 & 60381.10861248 & $359.5\pm 0.7$ & & & \\[2pt]
158 & B05057 & 60381.11241305 & $365.5\pm 0.4$ & 339.552 & $-10.0000$ & $3.304$ \\*
 & B05059 & 60381.11241698 & $355.5\pm 3$ & & & \\[2pt]
159 & B05185 & 60381.1192817 & $381.5\pm 4.7$ & 39.744 & $-17.0000$ & $3.221$ \\*
 & B05186 & 60381.11928216 & $364.5\pm 2.4$ & & & \\[2pt]
160 & B05311 & 60381.1254381 & $367.5\pm 0.3$ & 127.872 & $-4.0000$ & $3.831$ \\*
 & B05314 & 60381.12543958 & $363.5\pm 1$ & & & \\[2pt]
161 & B05378 & 60381.12768986 & $370.5\pm 2.3$ & 26.784 & $-11.0000$ & $3.926$ \\*
 & B05379 & 60381.12769017 & $359.5\pm 1.6$ & & & \\[2pt]
162 & B05475 & 60381.13244941 & $364.5\pm 0.2$ & 177.120 & $-9.0000$ & $12.362$ \\*
 & B05476 & 60381.13245146 & $355.5\pm 0.7$ & & & \\[2pt]
163 & B05490 & 60381.13332336 & $362.5\pm 0.6$ & 680.832 & $+5.0000$ & $6.402$ \\*
 & B05491 & 60381.13333124 & $367.5\pm 0.5$ & & & \\[2pt]
164 & B05505 & 60381.13393099 & $357.5\pm 2.9$ & 111.456 & $+9.0000$ & $3.039$ \\*
 & B05506 & 60381.13393228 & $366.5\pm 0.6$ & & & \\[2pt]
165 & B05589 & 60381.13782703 & $360.5\pm 0.7$ & 106.272 & $+8.0000$ & $10.505$ \\*
 & B05590 & 60381.13782826 & $368.5\pm 0.3$ & & & \\[2pt]
166 & B05615 & 60381.13929435 & $362.5\pm 1.4$ & 234.144 & $-7.0000$ & $4.950$ \\*
 & B05618 & 60381.13929706 & $355.5\pm 0.2$ & & & \\[2pt]
167 & B05698 & 60381.1447976 & $357.5\pm 0.7$ & 163.296 & $+5.0000$ & $3.194$ \\*
 & B05699 & 60381.14479949 & $362.5\pm 1.4$ & & & \\[2pt]
168 & B05764 & 60381.14888655 & $365.5\pm 0.1$ & 15.552 & $-3.0000$ & $3.313$ \\*
 & B05765 & 60381.14888673 & $362.5\pm 0.9$ & & & \\[2pt]
169 & B05830 & 60381.15192947 & $363.5\pm 0.8$ & 333.504 & $+4.0000$ & $3.123$ \\*
 & B05831 & 60381.15193333 & $367.5\pm 1$ & & & \\[2pt]
170 & B05900 & 60381.15582177 & $383.5\pm 4.3$ & 402.624 & $-16.0000$ & $3.696$ \\*
 & B05901 & 60381.15582643 & $367.5\pm 0.5$ & & & \\[2pt]
171 & B05949 & 60381.15897584 & $365.5\pm 1.5$ & 769.824 & $+17.0000$ & $6.007$ \\*
 & B05952 & 60381.15898475 & $382.5\pm 2.4$ & & & \\[2pt]
172 & B06097 & 60381.16720345 & $363.5\pm 0.3$ & 32.832 & $+3.0000$ & $7.071$ \\*
 & B06099 & 60381.16720383 & $366.5\pm 0.3$ & & & \\[2pt]
173 & B06121 & 60381.1685564 & $369.5\pm 0.3$ & 46.656 & $-4.0000$ & $9.428$ \\*
 & B06122 & 60381.16855694 & $365.5\pm 0.3$ & & & \\[2pt]
174 & B06243 & 60381.17620721 & $386.5\pm 2.1$ & 9.504 & $-19.0000$ & $8.888$ \\*
 & B06244 & 60381.17620732 & $367.5\pm 0.4$ & & & \\[2pt]
175 & B06281 & 60381.17871418 & $369.5\pm 0.5$ & 119.232 & $-9.0000$ & $14.056$ \\*
 & B06282 & 60381.17871556 & $360.5\pm 0.4$ & & & \\[2pt]
176 & B06409 & 60381.18623545 & $367.5\pm 0.6$ & 19.008 & $+3.0000$ & $3.841$ \\*
 & B06410 & 60381.18623567 & $370.5\pm 0.5$ & & & \\[2pt]
177 & B06423 & 60381.18692409 & $361.5\pm 1.2$ & 12.096 & $+15.0000$ & $7.809$ \\*
 & B06424 & 60381.18692423 & $376.5\pm 1.5$ & & & \\[2pt]
178 & B06425 & 60381.18692441 & $378.5\pm 1$ & 29.376 & $-20.0000$ & $19.612$ \\*
 & B06426 & 60381.18692475 & $358.5\pm 0.2$ & & & \\[2pt]
179 & B06466 & 60381.1895716 & $369.5\pm 0.4$ & 302.400 & $-6.0000$ & $6.092$ \\*
 & B06468 & 60381.1895751 & $363.5\pm 0.9$ & & & \\[2pt]
180 & B06493 & 60381.1913195 & $341.5\pm 0.7$ & 11.232 & $+22.0000$ & $12.597$ \\*
 & B06494 & 60381.19131963 & $363.5\pm 1.6$ & & & \\[2pt]
181 & B06497 & 60381.19152453 & $369.5\pm 0.8$ & 6.912 & $-6.0000$ & $7.276$ \\*
 & B06498 & 60381.19152461 & $363.5\pm 0.2$ & & & \\[2pt]
182 & B06588 & 60381.19733692 & $362.5\pm 1.8$ & 161.568 & $+6.0000$ & $3.313$ \\*
 & B06589 & 60381.19733879 & $368.5\pm 0.2$ & & & \\[2pt]
183 & B06595 & 60381.19786827 & $359.5\pm 1.9$ & 600.480 & $+10.0000$ & $4.237$ \\*
 & B06596 & 60381.19787522 & $369.5\pm 1.4$ & & & \\[2pt]
184 & B06604 & 60381.19803507 & $371.5\pm 1$ & 174.528 & $-13.0000$ & $6.055$ \\*
 & B06605 & 60381.19803709 & $358.5\pm 1.9$ & & & \\[2pt]
185 & B06647 & 60381.2012819 & $365.5\pm 0.5$ & 49.248 & $+8.0000$ & $3.546$ \\*
 & B06648 & 60381.20128247 & $373.5\pm 2.2$ & & & \\[2pt]
186 & B06833 & 60381.21249586 & $369.5\pm 1.7$ & 59.616 & $-7.0000$ & $3.271$ \\*
 & B06834 & 60381.21249655 & $362.5\pm 1.3$ & & & \\[2pt]
187 & B06842 & 60381.21281891 & $375.5\pm 0.6$ & 41.472 & $-2.0000$ & $3.288$ \\*
 & B06843 & 60381.21281939 & $373.5\pm 0.1$ & & & \\[2pt]
188 & B06970 & 60382.17645295 & $369.5\pm 2.5$ & 10.368 & $-8.0000$ & $3.112$ \\*
 & B06971 & 60382.17645307 & $361.5\pm 0.6$ & & & \\[2pt]
189 & B06971 & 60382.17645307 & $361.5\pm 0.6$ & 27.648 & $+9.0000$ & $5.571$ \\*
 & B06972 & 60382.17645339 & $370.5\pm 1.5$ & & & \\[2pt]
190 & B06993 & 60382.17735378 & $363.5\pm 0.8$ & 10.368 & $+7.0000$ & $4.586$ \\*
 & B06994 & 60382.1773539 & $370.5\pm 1.3$ & & & \\[2pt]
191 & B07002 & 60382.17807118 & $371.5\pm 2.1$ & 642.816 & $-8.0000$ & $3.239$ \\*
 & B07003 & 60382.17807862 & $363.5\pm 1.3$ & & & \\[2pt]
192 & B07025 & 60382.17962236 & $353.5\pm 4$ & 103.680 & $+14.0000$ & $3.483$ \\*
 & B07029 & 60382.17962356 & $367.5\pm 0.4$ & & & \\[2pt]
193 & B07029 & 60382.17962356 & $367.5\pm 0.4$ & 908.928 & $-6.0000$ & $3.254$ \\*
 & B07031 & 60382.17963408 & $361.5\pm 1.8$ & & & \\[2pt]
194 & B07060 & 60382.18179582 & $367.5\pm 0.3$ & 59.616 & $-3.0000$ & $9.487$ \\*
 & B07061 & 60382.18179651 & $364.5\pm 0.1$ & & & \\[2pt]
195 & B07071 & 60382.18299139 & $364.5\pm 0.7$ & 12.960 & $+18.0000$ & $12.957$ \\*
 & B07072 & 60382.18299154 & $382.5\pm 1.2$ & & & \\[2pt]
196 & B07072 & 60382.18299154 & $382.5\pm 1.2$ & 378.432 & $-20.0000$ & $12.804$ \\*
 & B07073 & 60382.18299592 & $362.5\pm 1$ & & & \\[2pt]
197 & B07181 & 60382.18858966 & $372.5\pm 2.1$ & 72.576 & $-10.0000$ & $3.616$ \\*
 & B07182 & 60382.1885905 & $362.5\pm 1.8$ & & & \\[2pt]
198 & B07251 & 60382.19264156 & $362.5\pm 0.4$ & 22.464 & $+8.0000$ & $5.882$ \\*
 & B07252 & 60382.19264182 & $370.5\pm 1.3$ & & & \\[2pt]
199 & B07381 & 60382.20663629 & $360.5\pm 0.5$ & 576.288 & $+11.0000$ & $20.426$ \\*
 & B07382 & 60382.20664296 & $371.5\pm 0.2$ & & & \\[2pt]
200 & B07471 & 60382.21468307 & $365.5\pm 0.4$ & 111.456 & $+6.0000$ & $4.743$ \\*
 & B07474 & 60382.21468436 & $371.5\pm 1.2$ & & & \\[2pt]
201 & B07478 & 60382.21511509 & $377.5\pm 1.2$ & 44.064 & $-17.0000$ & $3.073$ \\*
 & B07479 & 60382.2151156 & $360.5\pm 5.4$ & & & \\[2pt]
202 & B07617 & 60386.12717596 & $378.5\pm 6.2$ & 993.600 & $-41.0000$ & $3.988$ \\*
 & B07618 & 60386.12718746 & $337.5\pm 8.2$ & & & \\[2pt]
203 & B07631 & 60386.12888027 & $374.5\pm 0.1$ & 21.600 & $-3.0000$ & $3.721$ \\*
 & B07632 & 60386.12888052 & $371.5\pm 0.8$ & & & \\[2pt]
204 & B07748 & 60390.16233627 & $370.9\pm 0.5$ & 37.152 & $+13.2000$ & $4.641$ \\*
 & B07749 & 60390.1623367 & $384.1\pm 2.8$ & & & \\[2pt]
205 & B07813 & 60390.17137427 & $384.7\pm 3.8$ & 681.696 & $-18.2000$ & $4.001$ \\*
 & B07814 & 60390.17138216 & $366.5\pm 2.5$ & & & \\[2pt]
206 & B07821 & 60390.17159054 & $379.5\pm 0.1$ & 69.120 & $-2.4000$ & $7.589$ \\*
 & B07822 & 60390.17159134 & $377.1\pm 0.3$ & & & \\[2pt]
207 & B07822 & 60390.17159134 & $377.1\pm 0.3$ & 23.328 & $+1.8000$ & $5.692$ \\*
 & B07823 & 60390.17159161 & $378.9\pm 0.1$ & & & \\[2pt]
208 & B07874 & 60396.13725823 & $394.1\pm 1.3$ & 940.896 & $-13.0000$ & $7.926$ \\*
 & B07875 & 60396.13726912 & $381.1\pm 1$ & & & \\[2pt]
209 & B07894 & 60396.13848022 & $385.9\pm 1.7$ & 52.704 & $-15.0000$ & $6.811$ \\*
 & B07893 & 60396.13848083 & $370.9\pm 1.4$ & & & \\[2pt]
210 & B07922 & 60396.14003504 & $375.3\pm 0.6$ & 555.552 & $+9.8000$ & $6.434$ \\*
 & B07925 & 60396.14004147 & $385.1\pm 1.4$ & & & \\[2pt]
211 & B07961 & 60396.1425593 & $385.5\pm 1.1$ & 27.648 & $-6.4000$ & $3.441$ \\*
 & B07962 & 60396.14255962 & $379.1\pm 1.5$ & & & \\[2pt]
212 & B07975 & 60396.14348631 & $392.3\pm 0.3$ & 33.696 & $-4.4000$ & $5.777$ \\*
 & B07976 & 60396.1434867 & $387.9\pm 0.7$ & & & \\[2pt]
213 & B07999 & 60396.14511272 & $378.7\pm 0.7$ & 33.696 & $+7.2000$ & $5.183$ \\*
 & B08000 & 60396.14511311 & $385.9\pm 1.2$ & & & \\[2pt]
214 & B08295 & 60398.99405018 & $384.5\pm 0.5$ & 125.280 & $-6.2000$ & $6.022$ \\*
 & B08297 & 60398.99405163 & $378.3\pm 0.9$ & & & \\[2pt]
215 & B08515 & 60401.07756668 & $384.7\pm 3.2$ & 715.392 & $+15.0000$ & $4.474$ \\*
 & B08516 & 60401.07757496 & $399.7\pm 1$ & & & \\[2pt]
216 & B08516 & 60401.07757496 & $399.7\pm 1$ & 25.920 & $-13.4000$ & $4.977$ \\*
 & B08517 & 60401.07757526 & $386.3\pm 2.5$ & & & \\[2pt]
217 & B08565 & 60401.0815793 & $384.7\pm 1$ & 45.792 & $+5.2000$ & $3.329$ \\*
 & B08566 & 60401.08157983 & $389.9\pm 1.2$ & & & \\[2pt]
218 & B08741 & 60403.05796564 & $370.9\pm 3.6$ & 76.032 & $+21.4000$ & $5.767$ \\*
 & B08746 & 60403.05796652 & $392.3\pm 0.9$ & & & \\[2pt]
219 & B08969 & 60421.01035153 & $342.7\pm 1.3$ & 15.552 & $+19.4000$ & $13.550$ \\*
 & B08970 & 60421.01035171 & $362.1\pm 0.6$ & & & \\[2pt]
220 & B09026 & 60421.02615654 & $360.1\pm 0.9$ & 26.784 & $+13.6000$ & $8.601$ \\*
 & B09028 & 60421.02615685 & $373.7\pm 1.3$ & & & \\[2pt]
221 & B09154 & 60430.0307201 & $352.5\pm 1.4$ & 487.296 & $+17.8000$ & $8.372$ \\*
 & B09155 & 60430.03072574 & $370.3\pm 1.6$ & & & \\[2pt]
222 & B09198 & 60430.03839343 & $359.5\pm 0.8$ & 59.616 & $+13.2000$ & $8.648$ \\*
 & B09199 & 60430.03839412 & $372.7\pm 1.3$ & & & \\[2pt]
223 & B09510 & 60455.91788587 & $376.1\pm 0.6$ & 79.488 & $+14.4000$ & $19.969$ \\*
 & B09511 & 60455.91788679 & $390.5\pm 0.4$ & & & \\[2pt]
224 & B09632 & 60483.88302187 & $351.9\pm 3.1$ & 72.576 & $-23.8000$ & $3.036$ \\*
 & B09634 & 60483.88302271 & $328.1\pm 7.2$ & & & \\[2pt]
225 & B09740 & 60497.86784383 & $341.5\pm 3.6$ & 193.536 & $+14.8000$ & $3.333$ \\*
 & B09742 & 60497.86784607 & $356.3\pm 2.6$ & & & \\[2pt]
226 & B09752 & 60497.87081281 & $346.9\pm 1.2$ & 42.336 & $+12.6000$ & $7.740$ \\*
 & B09753 & 60497.8708133 & $359.5\pm 1.1$ & & & \\[2pt]
227 & B09784 & 60504.76416326 & $368.7\pm 2.3$ & 50.976 & $-9.6000$ & $3.357$ \\*
 & B09785 & 60504.76416385 & $359.1\pm 1.7$ & & & \\[2pt]
228 & B09891 & 60511.68729874 & $361.3\pm 2.2$ & 8.640 & $+22.2000$ & $8.688$ \\*
 & B09892 & 60511.68729884 & $383.5\pm 1.3$ & & & \\[2pt]
229 & B09953 & 60511.69552228 & $377.5\pm 3.7$ & 31.104 & $-14.4000$ & $3.607$ \\*
 & B09954 & 60511.69552264 & $363.1\pm 1.5$ & & & \\[2pt]
230 & B09963 & 60511.69669804 & $363.5\pm 0.7$ & 21.600 & $+5.2000$ & $6.045$ \\*
 & B09964 & 60511.69669829 & $368.7\pm 0.5$ & & & \\[2pt]
231 & B10330 & 60515.81473478 & $384.1\pm 1$ & 76.896 & $-4.0000$ & $3.831$ \\*
 & B10332 & 60515.81473567 & $380.1\pm 0.3$ & & & \\[2pt]
232 & B10642 & 60518.74916247 & $388.3\pm 5.7$ & 94.176 & $-17.8000$ & $3.092$ \\*
 & B10643 & 60518.74916356 & $370.5\pm 0.8$ & & & \\[2pt]
233 & B10679 & 60518.75440049 & $377.5\pm 0.6$ & 19.872 & $-5.2000$ & $5.640$ \\*
 & B10680 & 60518.75440072 & $372.3\pm 0.7$ & & & \\[2pt]
234 & B10728 & 60519.77061907 & $371.7\pm 1.6$ & 63.072 & $+10.8000$ & $5.562$ \\*
 & B10729 & 60519.7706198 & $382.5\pm 1.1$ & & & \\[2pt]
235 & B10729 & 60519.7706198 & $382.5\pm 1.1$ & 46.656 & $-32.4000$ & $19.026$ \\*
 & B10730 & 60519.77062034 & $350.1\pm 1.3$ & & & \\[2pt]
236 & B10740 & 60519.77173812 & $371.3\pm 1$ & 655.776 & $-11.0000$ & $4.919$ \\*
 & B10741 & 60519.77174571 & $360.3\pm 2$ & & & \\[2pt]
237 & B10765 & 60519.77423734 & $370.5\pm 1.9$ & 39.744 & $-24.6000$ & $8.036$ \\*
 & B10766 & 60519.7742378 & $345.9\pm 2.4$ & & & \\[2pt]
238 & B10767 & 60519.77461986 & $372.7\pm 0.9$ & 19.008 & $+5.6000$ & $3.733$ \\*
 & B10768 & 60519.77462008 & $378.3\pm 1.2$ & & & \\[2pt]
239 & B10783 & 60519.77531175 & $363.5\pm 0.3$ & 67.392 & $-3.8000$ & $10.539$ \\*
 & B10784 & 60519.77531253 & $359.7\pm 0.2$ & & & \\[2pt]
240 & B10891 & 60519.78522405 & $382.9\pm 2$ & 489.024 & $-22.0000$ & $6.102$ \\*
 & B10892 & 60519.78522971 & $360.9\pm 3$ & & & \\[2pt]
241 & B10988 & 60521.81144067 & $389.5\pm 1.9$ & 90.720 & $-19.6000$ & $8.722$ \\*
 & B10989 & 60521.81144172 & $369.9\pm 1.2$ & & & \\[2pt]
242 & B11129 & 60524.79439843 & $371.1\pm 1.8$ & 165.024 & $-19.4000$ & $6.642$ \\*
 & B11130 & 60524.79440034 & $351.7\pm 2.3$ & & & \\[2pt]
243 & B11404 & 60539.71584555 & $324.1\pm 0.3$ & 26.784 & $+2.8000$ & $3.277$ \\*
 & B11405 & 60539.71584586 & $326.9\pm 0.8$ & & & \\[2pt]
244 & B11500 & 60543.74767232 & $327.9\pm 0.9$ & 203.040 & $+3.2000$ & $3.373$ \\*
 & B11502 & 60543.74767467 & $331.1\pm 0.3$ & & & \\[2pt]
245 & B12345 & 60637.48704765 & $406.9\pm 2.6$ & 52.704 & $-17.0000$ & $6.314$ \\*
 & B12346 & 60637.48704826 & $389.9\pm 0.7$ & & & \\[2pt]
246 & B12475 & 60653.37250579 & $379.9\pm 1.6$ & 47.520 & $-6.0000$ & $3.354$ \\*
 & B12476 & 60653.37250634 & $373.9\pm 0.8$ & & & \\[2pt]
247 & B12584 & 60653.39758267 & $383.5\pm 2.2$ & 81.216 & $+34.2000$ & $15.159$ \\*
 & B12585 & 60653.39758361 & $417.7\pm 0.5$ & & & \\[2pt]
248 & B12585 & 60653.39758361 & $417.7\pm 0.5$ & 8.640 & $-22.4000$ & $7.365$ \\*
 & B12586 & 60653.39758371 & $395.3\pm 3$ & & & \\[2pt]
249 & B12727 & 60653.42733499 & $391.7\pm 0.2$ & 43.200 & $+2.6000$ & $11.628$ \\*
 & B12728 & 60653.42733549 & $394.3\pm 0.1$ & & & \\[2pt]
250 & B13253 & 60669.41439833 & $363.1\pm 1.1$ & 330.048 & $-26.0000$ & $3.774$ \\*
 & B13254 & 60669.41440215 & $337.1\pm 6.8$ & & & \\[2pt]
251 & B13375 & 60670.40343609 & $352.9\pm 1.2$ & 54.432 & $+6.4000$ & $3.617$ \\*
 & B13376 & 60670.40343672 & $359.3\pm 1.3$ & & & \\[2pt]
252 & B13490 & 60676.31677143 & $356.5\pm 1.7$ & 94.176 & $-8.2000$ & $4.263$ \\*
 & B13491 & 60676.31677252 & $348.3\pm 0.9$ & & & \\[2pt]
253 & B13536 & 60676.32135618 & $365.5\pm 3$ & 541.728 & $-15.2000$ & $4.934$ \\*
 & B13537 & 60676.32136245 & $350.3\pm 0.7$ & & & \\[2pt]
254 & B13572 & 60676.32481948 & $355.5\pm 0.9$ & 31.104 & $-12.2000$ & $6.342$ \\*
 & B13573 & 60676.32481984 & $343.3\pm 1.7$ & & & \\[2pt]
255 & B13573 & 60676.32481984 & $343.3\pm 1.7$ & 15.552 & $+17.0000$ & $8.170$ \\*
 & B13574 & 60676.32482002 & $360.3\pm 1.2$ & & & \\[2pt]
256 & B13644 & 60676.33131123 & $351.7\pm 0.7$ & 15.552 & $+3.4000$ & $3.952$ \\*
 & B13645 & 60676.33131141 & $355.1\pm 0.5$ & & & \\[2pt]
257 & B13975 & 60676.36245311 & $349.5\pm 0.1$ & 28.512 & $+3.6000$ & $8.731$ \\*
 & B13976 & 60676.36245344 & $353.1\pm 0.4$ & & & \\[2pt]
258 & B14090 & 60676.37336275 & $355.1\pm 0.9$ & 29.376 & $-18.6000$ & $4.053$ \\*
 & B14091 & 60676.37336309 & $336.5\pm 4.5$ & & & \\[2pt]
259 & B14305 & 60683.30805664 & $352.5\pm 1.9$ & 76.032 & $-18.4000$ & $7.992$ \\*
 & B14306 & 60683.30805752 & $334.1\pm 1.3$ & & & \\[2pt]
260 & B14306 & 60683.30805752 & $334.1\pm 1.3$ & 77.760 & $+26.0000$ & $11.294$ \\*
 & B14307 & 60683.30805842 & $360.1\pm 1.9$ & & & \\[2pt]
261 & B14315 & 60683.30847094 & $350.1\pm 0.5$ & 31.104 & $+6.0000$ & $6.975$ \\*
 & B14316 & 60683.3084713 & $356.1\pm 0.7$ & & & \\[2pt]
262 & B14354 & 60683.31386814 & $360.7\pm 0.7$ & 44.928 & $-10.8000$ & $7.315$ \\*
 & B14355 & 60683.31386866 & $349.9\pm 1.3$ & & & \\[2pt]
263 & B14430 & 60683.3293306 & $334.1\pm 0.7$ & 26.784 & $+23.2000$ & $26.969$ \\*
 & B14431 & 60683.32933091 & $357.3\pm 0.5$ & & & \\[2pt]
264 & B14602 & 60687.29950178 & $360.5\pm 0.5$ & 38.880 & $-6.6000$ & $3.937$ \\*
 & B14603 & 60687.29950223 & $353.9\pm 1.6$ & & & \\[2pt]
265 & B14716 & 60687.30773652 & $350.1\pm 0.5$ & 19.008 & $+21.6000$ & $33.734$ \\*
 & B14717 & 60687.30773674 & $371.7\pm 0.4$ & & & \\[2pt]
266 & B14881 & 60687.31985588 & $357.7\pm 0.2$ & 11.232 & $+10.0000$ & $12.127$ \\*
 & B14878 & 60687.31985601 & $367.7\pm 0.8$ & & & \\[2pt]
267 & B14878 & 60687.31985601 & $367.7\pm 0.8$ & 23.328 & $-19.4000$ & $10.845$ \\*
 & B14884 & 60687.31985628 & $348.3\pm 1.6$ & & & \\[2pt]
268 & B14917 & 60687.32234139 & $360.9\pm 1.2$ & 26.784 & $+5.2000$ & $3.467$ \\*
 & B14918 & 60687.3223417 & $366.1\pm 0.9$ & & & \\[2pt]
269 & B14956 & 60687.32606291 & $395.7\pm 9.2$ & 96.768 & $-34.4000$ & $3.738$ \\*
 & B14957 & 60687.32606403 & $361.3\pm 0.2$ & & & \\[2pt]
270 & B15106 & 60690.24935695 & $360.1\pm 1.4$ & 28.512 & $-9.0000$ & $4.087$ \\*
 & B15108 & 60690.24935728 & $351.1\pm 1.7$ & & & \\[2pt]
271 & B15171 & 60690.25388832 & $368.7\pm 1$ & 23.328 & $-7.6000$ & $4.865$ \\*
 & B15172 & 60690.25388859 & $361.1\pm 1.2$ & & & \\[2pt]
272 & B15335 & 60690.2665034 & $360.5\pm 1$ & 24.192 & $+8.4000$ & $5.940$ \\*
 & B15336 & 60690.26650368 & $368.9\pm 1$ & & & \\[2pt]
273 & B15336 & 60690.26650368 & $368.9\pm 1$ & 41.472 & $-8.4000$ & $8.046$ \\*
 & B15338 & 60690.26650416 & $360.5\pm 0.3$ & & & \\[2pt]
274 & B15338 & 60690.26650416 & $360.5\pm 0.3$ & 11.232 & $+3.6000$ & $5.367$ \\*
 & B15339 & 60690.26650429 & $364.1\pm 0.6$ & & & \\[2pt]
275 & B15392 & 60690.27054348 & $371.7\pm 1.9$ & 27.648 & $-6.4000$ & $3.044$ \\*
 & B15393 & 60690.2705438 & $365.3\pm 0.9$ & & & \\[2pt]
276 & B15467 & 60690.27794861 & $355.5\pm 2.9$ & 8.640 & $+11.4000$ & $3.080$ \\*
 & B15468 & 60690.27794871 & $366.9\pm 2.3$ & & & \\[2pt]
277 & B15626 & 60690.28841273 & $362.1\pm 1.7$ & 199.584 & $+8.0000$ & $3.529$ \\*
 & B15629 & 60690.28841504 & $370.1\pm 1.5$ & & & \\[2pt]
278 & B15724 & 60690.29688404 & $365.3\pm 2.7$ & 12.096 & $-12.4000$ & $3.129$ \\*
 & B15725 & 60690.29688418 & $352.9\pm 2.9$ & & & \\[2pt]
279 & B15963 & 60690.31409599 & $370.7\pm 1.4$ & 177.984 & $-9.4000$ & $4.748$ \\*
 & B15966 & 60690.31409805 & $361.3\pm 1.4$ & & & \\[2pt]
280 & B15966 & 60690.31409805 & $361.3\pm 1.4$ & 44.928 & $+6.4000$ & $4.305$ \\*
 & B15968 & 60690.31409857 & $367.7\pm 0.5$ & & & \\[2pt]
281 & B15980 & 60690.31642469 & $362.3\pm 0.1$ & 15.552 & $+0.6000$ & $4.243$ \\*
 & B15981 & 60690.31642487 & $362.9\pm 0.1$ & & & \\[2pt]
282 & B16195 & 60694.28697524 & $377.9\pm 2.6$ & 38.880 & $-25.6000$ & $9.669$ \\*
 & B16196 & 60694.28697569 & $352.3\pm 0.5$ & & & \\[2pt]
283 & B16864 & 60756.07797583 & $289.5\pm 0.6$ & 28.512 & $-2.6000$ & $3.329$ \\*
 & B16865 & 60756.07797616 & $286.9\pm 0.5$ & & & \\[2pt]
284 & B17019 & 60803.98359525 & $232.1\pm 1.6$ & 42.336 & $-7.6000$ & $4.028$ \\*
 & B17021 & 60803.98359574 & $224.5\pm 1$ & & & \\[2pt]
285 & B17021 & 60803.98359574 & $224.5\pm 1$ & 26.784 & $+17.6000$ & $15.092$ \\*
 & B17022 & 60803.98359605 & $242.1\pm 0.6$ & & & \\[2pt]
286 & B17026 & 60803.98397052 & $232.1\pm 0.6$ & 12.960 & $+15.0000$ & $22.361$ \\*
 & B17027 & 60803.98397067 & $247.1\pm 0.3$ & & & \\[2pt]
287 & B17292 & 60820.98504023 & $273.7\pm 2.1$ & 23.328 & $-23.8000$ & $8.207$ \\*
 & B17293 & 60820.9850405 & $249.9\pm 2$ & & & \\[2pt]
288 & B17328 & 60824.89057637 & $250.9\pm 1.7$ & 975.456 & $-6.8000$ & $3.837$ \\*
 & B17329 & 60824.89058766 & $244.1\pm 0.5$ & & & \\[2pt]
\end{longtable}
\noindent\textit{Notes.} We selected consecutive catalog entries with
$0<\Delta t<1~\mathrm{s}$ and
$Z=|\Delta\mathrm{RM}|/\sqrt{\sigma_1^2+\sigma_2^2}>3$,
where $\Delta\mathrm{RM}=\mathrm{RM}_2-\mathrm{RM}_1$.
We assumed independent errors and used the larger side of each asymmetric
uncertainty. We identified neighbors before excluding invalid measurements.
A burst may belong to two pairs.
For FRB 20201124A, burst numbers are one-based data-row indices and times
are barycentric arrival times at 1500 MHz. For FRB 20220529A, we give
the leading burst identifiers and TDB times. For FRB 20240114A, we give
catalog identifiers and topocentric times. All time differences use
the original MJD precision. Selection precedes rounding.
\par
\endgroup

\bibliography{sample702}{}

\bibliographystyle{aasjournalv7.1}

\end{document}